\PassOptionsToPackage{table,xcdraw}{xcolor}
\documentclass[11pt,a4paper]{article}
\pdfoutput=1

\makeatletter
\def\@fpheader{}
\makeatother

\usepackage{jheppub}
\usepackage{gensymb}
\DeclareSymbolFont{matha}{OML}{txmi}{m}{it}
\DeclareMathSymbol{\varv}{\mathord}{matha}{118}
\usepackage{amsmath}
\usepackage{tikz-feynman}
\usepackage{amssymb}
\usepackage{mathrsfs}
\usepackage{graphicx}
\usepackage{subfigure}
\usepackage{pstricks}
\usepackage{bm}
\usepackage{pbox}
\usepackage{placeins}
\usepackage{booktabs}
\usepackage[T1]{fontenc}
\usepackage{footnote}
\usepackage{pdfpages}
\usepackage{hhline}
\usepackage{multirow}
\usepackage{multicol}
\usepackage{enumitem}
\usepackage[toc,page]{appendix}
\allowdisplaybreaks
\usepackage{comment}
\usepackage{float}
\usepackage{slashed}
\usepackage{xcolor}
\usepackage{textcomp}
\usepackage{multirow}
\usepackage[numbers]{natbib}
\usepackage{notoccite}
\usepackage{indentfirst}
\usepackage{jheppub}
\usepackage{gensymb}
\DeclareSymbolFont{matha}{OML}{txmi}{m}{it}
\DeclareMathSymbol{\varv}{\mathord}{matha}{118}
\usepackage{amsmath}
\usepackage{array}
\usepackage{amssymb}
\usepackage{graphicx}
\usepackage{subfigure}
\usepackage{pstricks}
\usepackage{bm}
\usepackage{pbox}
\usepackage{placeins}
\usepackage{booktabs}
\usepackage[T1]{fontenc}
\usepackage{footnote}
\usepackage{pdfpages}
\usepackage{hhline}
\usepackage{multirow}
\usepackage{multicol}
\usepackage{enumitem}
\usepackage[toc,page]{appendix}
\allowdisplaybreaks
\usepackage{comment}
\usepackage{float}
\usepackage{slashed}
\usepackage{xcolor}
\usepackage{textcomp}
\usepackage{multirow}
\usepackage[numbers]{natbib}
\usepackage{notoccite}
\usepackage{soul}
\usepackage{extarrows}
\usepackage{makecell}
\usepackage{longtable}
\usepackage{physics}
\usepackage{comment}
\usepackage{blindtext}
\usepackage{csquotes}
\usepackage{soul}
\usepackage{slashed}
\usepackage{indentfirst}
\DeclareUnicodeCharacter{0304}{ }
\usepackage{rotating}
\usepackage{tabularx}
\usepackage{extarrows}
\usepackage{physics}
\usepackage{comment}
\usepackage{cancel}
\usepackage{blindtext}
\usepackage{csquotes}
\usepackage[none]{hyphenat}
\usepackage[normalem]{ulem}
\DeclareUnicodeCharacter{0304}{ }
\usepackage{rotating}
\usepackage{tabularx}
\usepackage{microtype}
\usepackage[many]{tcolorbox}
\definecolor{fg}{RGB}{34,139,34}

\renewcommand{\thetable}{\Roman{table}}

\def\figureautorefname~#1\null{Fig.\,#1\null}
\def\equationautorefname~#1\null{Eq.\,(#1)\null}
\def\tableautorefname~#1\null{Tab.\,#1\null}
\definecolor{MyDarkBlue}{rgb}{0.1, 0.1, 0.8} 
\definecolor{MyLightBlue}{rgb}{0.22,0.51,0.9}
\definecolor{MyGreen}{rgb}{0.0, 0.5, 0.0}
\definecolor{BrickRed}{rgb}{0.8, 0.25, 0.33}

\RequirePackage{hyperref}
\hypersetup{colorlinks=true, citecolor=MyGreen,linkcolor=BrickRed, urlcolor=MyLightBlue}
\usepackage{cleveref}
\crefname{equation}{Eq.}{Eqs.} 
\crefrangelabelformat{equation}{(#3#1#4--#5#2#6)}

\title{Quantum Imprints of Higgs and Light-Scalar CP Violation in $t\bar{t}$ production}
\author[a]{Dorival Gon\c{c}alves,}
\author[b]{Andr\'{e} Lessa,}
\author[c]{Alberto Navarro}
\affiliation[a]{Department of Physics, Oklahoma State University, Stillwater, OK 74078, USA}
\affiliation[b]{Instituto de F\'{i}sica, Universidade de S\~{a}o Paulo, 05315-970 S\~{a}o Paulo, Brazil}
\affiliation[c]{Institute for Convergence of Basic Studies, Seoultech, Seoul 01811, Republic of Korea}
\emailAdd{dorival@okstate.edu}\emailAdd{lessa@if.usp.br}\emailAdd{alberto.navarro1001@seoultech.ac.kr}

\abstract{We explore the $CP$ structure of Higgs and light-scalar couplings to the top quark through their one-loop effects on $t\bar t$ production at the LHC. In spin-summed observables, the scalar and pseudoscalar contributions can partially cancel near threshold, while their $CP$-violating interference vanishes. We show that quantum tomography of the $t\bar t$ spin state addresses both limitations. The $CP$-even spin coefficients help disentangle the scalar and pseudoscalar contributions, whereas $CP$-odd spin observables isolate their interference, which is linear in the Higgs-top $CP$ phase near the Standard Model (SM) point. Despite the loop suppression, the expected sensitivity to the pseudoscalar Higgs-top coupling with $304~\mathrm{fb}^{-1}$ is already stronger than the observed ATLAS constraint from $t\bar t h$ and $th$ production. At the HL-LHC, the expected $95\%$ CL bound on the Higgs-top $CP$ phase improves from $|\alpha|\lesssim26^\circ$ with the spin-summed differential rate alone to $6^\circ$ with full tomography. For additional top-philic scalars in the mass range
$50$--$300~\mathrm{GeV}$, we find that the HL-LHC can probe couplings of approximately half the SM top Yukawa strength, independently of the scalar decay branching fractions.}

\begin{document}
\maketitle

\section{Introduction}
\label{sec:intro}

Extensions of the Standard Model (SM) with a richer Higgs sector can accommodate new sources of $CP$ violation, a key ingredient for electroweak baryogenesis~\cite{Sakharov:1967dj,Gavela:1993ts,Morrissey:2012db}. From a theoretical perspective, Higgs-fermion interactions are particularly well motivated in this context. Whereas $CP$-odd Higgs couplings to gauge bosons arise from operators of dimension six or higher and are loop suppressed in weakly coupled renormalizable UV completions~\cite{Grzadkowski:2010es,Buckley:2015vsa},  scalar and pseudoscalar Yukawa interactions can coexist already at tree level in renormalizable extensions of the SM. Owing to the large top quark Yukawa coupling, the Higgs-top interaction provides a particularly sensitive probe of such effects and plays a key role in scenarios of electroweak baryogenesis~\cite{Fromme:2006wx,Goncalves:2022wbp,Goncalves:2023svb,Muhlleitner:2026uqd}. These considerations extend beyond the observed Higgs boson, as several extensions of the SM accommodate additional light scalars with preferential couplings to third-generation fermions~\cite{Batell:2021xsi,Goncalves:2016iyg,Bauer:2017ota,Blasi:2023hvb,Anuar:2024qsz}, providing new potential sources of $CP$ violation.

At the LHC, associated $t\bar t h$ and $th$ production provide direct access to the $CP$ structure of the Higgs-top interaction~\cite{Buckley:2015vsa,Gritsan:2016hjl,Goncalves:2018agy,Barman:2021yfh,Azevedo:2022jnd,Ackerschott:2023nax,Miralles:2024huv,Esmail:2024gdc}. The recent ATLAS combination of Run~2 and Run~3 diphoton data constrains the Higgs-top mixing angle to $|\alpha|\lesssim38^\circ$ at $95\%$ CL~\cite{ATLAS:2026dao}, complementing earlier ATLAS and CMS analyses in several Higgs decay channels~\cite{ATLAS:2020ior,CMS:2020cga,CMS:2021nnc,CMS:2022dbt,ATLAS:2023cbt,CMS:2024fdo}. Independent information can be obtained through gluon fusion Higgs production, in particular from the azimuthal correlations in $h+2j$ events~\cite{Hankele:2006ja,Klamke:2007cu,Englert:2012xt,Dolan:2014upa,Bernlochner:2018opw,CMS:2021nnc,ATLAS:2021pkb,CMS:2022uox}, although the interpretation of this channel in terms of the top Yukawa coupling can be obscured by additional contributions to the effective Higgs-gluon interaction~\cite{Banfi:2013yoa,Azatov:2013xha,Grojean:2013nya,Buschmann:2014twa,Buschmann:2014sia,Bernlochner:2018opw,Englert:2019xhk,Bahl:2020wee,Bhardwaj:2023ufl}. Complementary constraints arise from low energy measurements of electric dipole moments (EDMs), which can be considerably more stringent than those from collider studies but are also subject to assumptions about other Higgs interactions~\cite{Brod:2013cka,Chien:2015xha,Cirigliano:2016njn}. In particular, the limited experimental knowledge of the Higgs couplings to light fermions leaves room for suppressed Yukawa interactions or additional $CP$-violating phases, both of which can substantially relax the EDM bounds on the Higgs-top $CP$ phase~\cite{Brod:2013cka,Haisch:2019xyi,Brod:2022bww}. These considerations motivate complementary probes of the Higgs-top interaction with different sensitivity to the underlying new physics contributions.

In the present work, we explore the possibility of accessing $CP$ violation in scalar-top interactions without requiring on-shell production of the scalar. At $\sqrt{s}=13$~TeV, the $t\bar{t}$ production cross section is about three orders of magnitude larger than that of $t\bar{t}h$~\cite{Czakon:2013goa,Catani:2019iny,LHCHiggsCrossSectionWorkingGroup:2016ypw}. 
Although the Higgs-top interaction only contributes to $t\bar{t}$ production at one loop, the high statistics of this channel, the large top Yukawa coupling and the precision attained in the SM predictions render these virtual effects phenomenologically relevant~\cite{PhysRevLett.69.410,Kuhn:2013zoa,Martini:2021uey}. In particular, the exchange of a Higgs boson between the slowly moving top quarks modifies the invariant mass spectrum near the $t\bar{t}$ threshold, a feature already exploited by CMS and ATLAS to constrain the strength of the top Yukawa coupling~\cite{CMS:2019art,CMS:2020djy,ATLAS:2025ciy}.

This approach offers an interesting avenue to probe a broader class of scalar interactions than those of the observed Higgs boson~\cite{Maltoni:2024wyh}. Consider, for instance, an additional light top-philic scalar $S$. For $m_S<2m_t$, the on-shell decay $S\to t\bar{t}$ is kinematically forbidden, and direct searches must be tailored to the model-dependent decay phenomenology of $S$~\cite{Goncalves:2016qhh,Alvarez:2019uxp,Blasi:2023hvb,ATLAS:2023rvb,Batell:2026qdh}. Virtual corrections to continuum $t\bar{t}$ production, on the other hand, allow us to probe the scalar-top interaction independently of the decay branching fractions of $S$. Furthermore, in this mass regime, an effective field theory (EFT) description in which the scalar is integrated out is not appropriate. The scalar must be retained as an explicit degree of freedom, preserving the full mass and momentum dependence of the loop amplitudes. The phenomenological relevance of this dependence in differential $t\bar t$ distributions has also been explored in the context of virtual top-partner contributions~\cite{Lessa:2023tqc,Lessa:2026xon}.

In the presence of a scalar-pseudoscalar admixture, spin-summed $t\bar t$ distributions, such as the invariant mass spectrum $m_{t\bar t}$, can lose much of their sensitivity to the $CP$ structure of the scalar-top interaction. One-loop contributions from $CP$-even and $CP$-odd couplings can partially cancel~\cite{Kuhn:2013zoa,Martini:2021uey,Maltoni:2024wyh}, while their $CP$-violating interference vanishes upon summing over the top and antitop spins. This motivates the use of quantum tomography of the $t\bar t$ spin state as an analyzer of the underlying loop dynamics. Owing to the short lifetime of the top quark, its spin density matrix can be reconstructed from the angular distributions of its decay products~\cite{Bernreuther:1993hq,Mahlon:2010gw,Bernreuther:2015yna,Dong:2024xsg,Dong:2024xsb,Bahl:2026kig}.
The complete set of spin coefficients for $t\bar{t}$ has been measured at the LHC~\cite{ATLAS:2016bac,CMS:2019nrx,CMS:2024zkc}, with an EFT interpretation in terms of the chromomagnetic and chromoelectric dipole moments of the top quark~\cite{CMS:2019nrx}. Phenomenological studies have explored the sensitivity of the spin density matrix and its derived observables to new physics in the top sector~\cite{Aoude:2022imd,Fabbrichesi:2022ovb,Severi:2022qjy,Maltoni:2024tul,Aoude:2025jzc,Lamba:2026jfm,Lamba:2026sni,Perelstein:2026dbu}. The interpretation of the $t\bar t$ spin system as a two-qubit state~\cite{Afik:2020onf,Fabbrichesi:2021npl,Severi:2021cnj,Aguilar-Saavedra:2022uye,Afik:2022kwm,Dong:2023xiw,Han:2023fci,Barr:2024djo,White:2024nuc,Cheng:2024btk,Afik:2025ejh} has also provided the framework for the observation of quantum entanglement both near the production threshold~\cite{ATLAS:2023fsd,CMS:2024pts} and in the boosted regime~\cite{Dong:2023xiw,CMS:2024zkc}. 

In this work, we exploit quantum tomography to probe Higgs and light-scalar $CP$ violation through virtual corrections to continuum $t\bar t$ production. Previous studies of virtual Higgs and light-scalar contributions focused on spin-summed distributions~\cite{Martini:2021uey,Maltoni:2024wyh}, while Ref.~\cite{Erdogan:2026cbe} recently explored the sensitivity of the Higgs-induced production density matrix to the Higgs-top $CP$ structure, treating the top quarks as stable. Here, we develop a common Monte Carlo framework for the Higgs boson and additional top-philic scalars below the $t\bar t$ threshold, retaining the full mass and momentum dependence of the renormalized one-loop amplitudes and reconstructing the spin density matrix directly from the angular distributions of the spin correlated top quark decay products. Exploiting the CMS measurement of all fifteen tomographic coefficients, comprising the top and antitop polarization vectors and spin correlation matrix in the $(m_{t\bar t},\cos\theta_{\rm CM})$ plane and its full experimental covariance matrix~\cite{CMS:2024zkc}, we show that quantum tomography substantially enhances the sensitivity to both Higgs and light-scalar interactions. At fixed nonzero coupling strength, the scalar-pseudoscalar interference provides linear sensitivity to small $CP$ phases, whereas $CP$-even observables respond quadratically in the phase. Given the sizable and independently constrained strength of the Higgs-top interaction, this hierarchy accounts for the dominant gain in sensitivity to the Higgs-top $CP$ phase at the HL-LHC. For additional light scalars, we demonstrate that quantum tomography largely restores the sensitivity to mixed scalar-pseudoscalar interactions precisely where spin-summed distributions are least constraining. This opens a complementary avenue to probe top-philic scalars over a broad range of masses, independently of their decay phenomenology. We derive the expected sensitivities at the LHC and HL-LHC and assess their complementarity with direct Higgs-top measurements, neutron EDM constraints induced through the Weinberg operator, and four-top quark searches.

The remainder of this paper is organized as follows. In Sec.~\ref{sec:CPV}, we introduce the parametrization of the Higgs and light-scalar interactions with the top quark, allowing for $CP$ violation. In Sec.~\ref{sec:QT}, we review the quantum tomography of the $t\bar{t}$ spin state, and in Sec.~\ref{sec:symm}, we discuss the symmetry properties of the tomographic coefficients. In Sec.~\ref{sec:ana}, we investigate the impact of the scalar interactions on the kinematic distributions and tomographic observables, deriving the expected sensitivities at the LHC and HL-LHC. We summarize our findings in Sec.~\ref{sec:summary}. The details of the one-loop calculation and the neutron EDM analysis are respectively presented in Apps.~\ref{app:1-loop} and~\ref{app:edm}.

\section{Higgs and Light-Scalar CP Violation}
\label{sec:CPV}

We consider a neutral spin zero mass eigenstate $\phi$, which can be either the observed Higgs boson $h$ or an additional top-philic scalar $S$,\footnote{See, e.g., Ref.~\cite{Batell:2021xsi} for theoretical realizations of flavor-specific scalars.} coupled to the top quark through
\begin{equation}
{\cal L}_{\phi t\bar t}
=
-\frac{m_t}{v}\,
\phi\,\bar t
\left(c_\phi+i\tilde c_\phi\gamma_5\right)t .
\label{eq:Lag-S}
\end{equation}
The real dimensionless couplings $c_\phi$ and $\tilde c_\phi$ parametrize the scalar and pseudoscalar components of the interaction, respectively, with the common factor $m_t/v$ extracted by convention and $v\simeq 246$~GeV denoting the electroweak vacuum expectation value. The simultaneous presence of scalar and pseudoscalar components, $c_\phi\tilde c_\phi\neq0$, gives rise to $CP$ violation. For the Higgs boson, we write
\begin{equation}
c_h=\kappa_t\cos\alpha,
\qquad
\tilde c_h=\kappa_t\sin\alpha ,
\label{eq:Lag-h}
\end{equation}
where $\kappa_t$ controls the overall strength of the Higgs-top interaction and $\alpha$ its scalar-pseudoscalar admixture. The SM corresponds to $(\kappa_t,\alpha)=(1,0)$, or equivalently $(c_h,\tilde c_h)=(1,0)$. 
For a beyond the SM (BSM) scalar $S$, the couplings $c_S$ and $\tilde c_S$ are treated as independent parameters. We will also make use of the polar parametrization $(c_S,\tilde{c}_S)=|C_S|(\cos\alpha,\sin\alpha)$, where $|C_S|=\sqrt{c_S^2+\tilde{c}_S^2}$. In this scenario, the SM limit corresponds to $|C_S|=0$.

\begin{figure}[!tb]
    \centering
    \begin{minipage}[c]{0.23\textwidth}
    \includegraphics[scale=0.95]{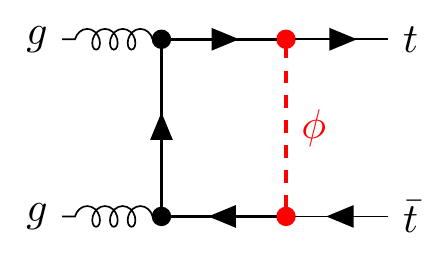}
    \end{minipage}
    \begin{minipage}[c]{0.22\textwidth}
    \includegraphics[scale=0.95]{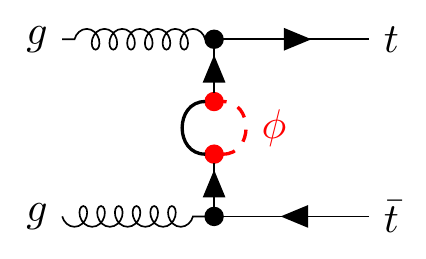}
    \end{minipage}
    \begin{minipage}[c]{0.27\textwidth}
    \includegraphics[scale=0.95]{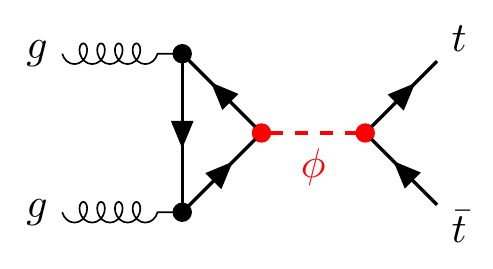}
    \end{minipage}
    \begin{minipage}[c]{0.24\textwidth}
    \includegraphics[scale=0.95]{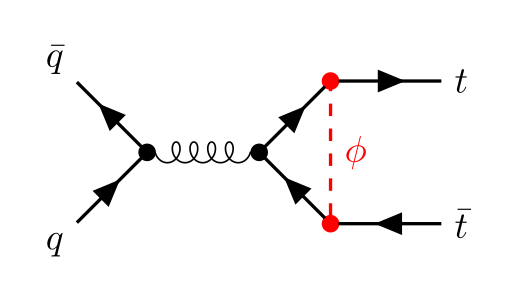}
    \end{minipage}
    \caption{Representative one-loop Feynman diagrams contributing to $t\bar{t}$ production at the LHC through the virtual exchange of a neutral scalar $\phi$, corresponding either to the Higgs boson $h$ or to an additional scalar $S$.}
    \label{fig:feyn}
\end{figure}

Top quark pair production at the LHC is dominated by QCD, with the interaction in~\autoref{eq:Lag-S} entering through the interference of the scalar-induced one-loop amplitudes with the tree-level QCD amplitudes. Representative Feynman diagrams are shown in~\autoref{fig:feyn}, with details of the calculation provided in~\autoref{app:1-loop}. For an additional scalar $S$, we restrict our analysis to $m_S<2m_t$, focusing on nonresonant corrections to continuum $t\bar t$ production.\footnote{For $m_S\geq 2m_t$, the loop-induced $gg\to S\to t\bar t$ contribution can become resonant, requiring a dedicated $t\bar t$ resonance search that accounts for interference with the QCD continuum.}  We do not include associated $pp\to t\bar{t}\phi$ production, which can give rise to distinct experimental signatures and whose potential contribution to the $t\bar{t}$ sample depends on the scalar decay phenomenology and event selection~\cite{Goncalves:2016qhh,Alvarez:2019uxp,Blasi:2023hvb,ATLAS:2023rvb}. For the scalar masses considered here, the one-loop corrections are separately infrared finite, and the impact of real scalar emission on the distributions has been shown to be small~\cite{Maltoni:2024wyh}. 

At the perturbative order considered, scalar-induced contributions to the unnormalized $t\bar{t}$ production density matrix depend on three coupling combinations: $c_\phi^2$, $\tilde c_\phi^{\,2}$, and $c_\phi\tilde c_\phi$. Spin-summed observables are sensitive only to the first two~\cite{Martini:2021uey,Maltoni:2024wyh}, as the $CP$-violating contribution proportional to $c_\phi\tilde c_\phi$ vanishes upon summing over the top and antitop spins. In contrast, the spin density matrix provides access to all three coupling structures~\cite{Bernreuther:1993hq,Bernreuther:2015yna}. While $c_\phi^2$ and $\tilde c_\phi^{\,2}$ terms modify $CP$-even components, the $c_\phi\tilde c_\phi$ interference generates $CP$-odd polarization differences and antisymmetric spin correlations. These considerations motivate the quantum tomography of the $t\bar{t}$ spin state discussed in the following section.

\section{Quantum Tomography}
\label{sec:QT}

The $t\bar t$ spin state forms a two-qubit system and can be fully described by its normalized spin density matrix
\begin{align}
    \rho = \frac{1}{4}\left[\mathbb{I}\otimes\mathbb{I} + \sum\limits_i\,\left(B_i\sigma_i\otimes\mathbb{I} + \bar{B}_i\mathbb{I}\otimes\sigma_i \right) - \sum\limits_{ij}\,C_{ij}\sigma_i\otimes\sigma_j\right]\,,
    \label{eq:rhott}
\end{align}
where $\sigma_i$ are the Pauli matrices, $B_i$ ($\bar B_i$) are the components of the top (antitop) polarization vector, and $C_{ij}$ denote the top-antitop spin correlations.\footnote{The minus sign in the last term of~\autoref{eq:rhott} ensures that the differential distribution from~\autoref{eq:angular-distribution} follows the conventions adopted by CMS in Ref.~\cite{CMS:2024zkc}. This choice simplifies comparison with the CMS results and the sensitivity analysis in~\autoref{sec:analysis-stat}, which uses the CMS covariance matrix for the differential rate and spin coefficients.} Hence, the measurement of the fifteen independent coefficients $\{B_i,\bar B_i,C_{ij}\}$ provides a complete quantum tomography of the $t\bar t$ spin state.

We reconstruct the spin density matrix in the helicity basis $\{\hat{n}\,,\hat{r}\,,\hat{k}\}$, defined event by event in the $t\bar t$ rest frame~\cite{Bernreuther:2015yna,CMS:2024zkc}. A single orthonormal triad is constructed from the top quark direction and used to resolve both the top and antitop spin degrees of freedom: 
\begin{align} 
\hat k = \frac{\vec p_t}{|\vec p_t|}, \qquad \hat r = \mathrm{sign}(\cos\theta_{\rm CM}) \frac{\hat p-\cos\theta_{\rm CM}\hat k} {\sin\theta_{\rm CM}}, \qquad \hat n = \hat r\times\hat k, 
\label{eq:helicity-basis} 
\end{align} 
where $\hat p=(0,0,1)$ denotes the beam direction and $\cos\theta_{\rm CM}=\hat k\cdot\hat p$. The $\mathrm{sign}(\cos\theta_{\rm CM})$ prescription ensures that the spin axes are invariant under interchange of the two beam directions.

Owing to the short lifetime of the top quark, the spin information encoded in~\autoref{eq:rhott} is transferred to the top decay products before hadronization. Denoting the spin analyzers from the top and antitop decays by 1 and 2, respectively, their joint angular distribution is given by
\begin{align} 
\frac{1}{\sigma} \frac{d\sigma}{d\Omega_1d\Omega_2} = \frac{1}{(4\pi)^2} \left( 1 +\beta_1 B_i\cos\theta_i +\beta_2\bar B_i\cos\bar\theta_i -\beta_1\beta_2 C_{ij}\cos\theta_i\cos\bar\theta_j \right), 
\label{eq:angular-distribution} 
\end{align} 
where summation over repeated indices is implied and $\beta_{1,2}$ denote the corresponding spin-analyzing powers. The charged lepton and the down-type quark or antiquark from the hadronic $W$ decay provide maximal spin-analyzing power at leading order, with
$\beta_{\ell^\pm}=\pm1$ and $\beta_{\bar d/d}=\pm1$~\cite{Dong:2023xiw,Dong:2024xsg,Dong:2024xsb}.
The solid angles are defined as $d\Omega_1=d\cos\theta\,d\phi$ and $d\Omega_2=d\cos\bar\theta\,d\bar\phi$, with 
\begin{align} 
\cos\theta_k &= \cos\theta, & \cos\theta_n &= \sin\theta\cos\phi, & \cos\theta_r &= \sin\theta\sin\phi \,,
\end{align} 
and analogous expressions for the antitop decay analyzer. The angles $\theta_i$ and $\bar\theta_i$ are defined in the respective top and antitop rest frames, with respect to the
common spin axes of \autoref{eq:helicity-basis}.

The polarization and spin correlation coefficients can be extracted through angular asymmetries of the top and antitop decay products~\cite{Dong:2023xiw} 
\begin{align} 
\frac{ N(\cos\theta_i>0)-N(\cos\theta_i<0) }{ N(\cos\theta_i>0)+N(\cos\theta_i<0) } &= \frac{\beta_1}{2}B_i\,, \label{eq:B-coef}\\ 
\frac{ N(\cos\bar\theta_i>0)-N(\cos\bar\theta_i<0) }{ N(\cos\bar\theta_i>0)+N(\cos\bar\theta_i<0) } &= \frac{\beta_2}{2}\bar B_i\,, \label{eq:Bbar-coef} \\ 
\frac{ N(\cos\theta_i\cos\bar\theta_j>0) -N(\cos\theta_i\cos\bar\theta_j<0) }{ N(\cos\theta_i\cos\bar\theta_j>0) +N(\cos\theta_i\cos\bar\theta_j<0) } &= -\frac{\beta_1\beta_2}{4}C_{ij}\,, \label{eq:C-coef} 
\end{align} 
where $N(\cdot)$ denotes the number of events satisfying the corresponding condition. These relations directly follow from~\autoref{eq:angular-distribution} upon integration over the decay phase space.

\section{Discrete Symmetries}
\label{sec:symm}

The discrete symmetries of the $t\bar t$ spin density matrix identify the tomographic observables sensitive to the scalar-pseudoscalar interference. In the common spin basis of~\autoref{eq:helicity-basis}, $CP$ transformation exchanges the top and antitop spin degrees of freedom while leaving the basis vectors unchanged. Comparing $CP$-related configurations, the coefficients transform as
\begin{align}
CP:\qquad B_i \leftrightarrow \bar B_i\,,
\qquad C_{ij} \leftrightarrow C_{ji}\,.
\label{eq:CP-transformation}
\end{align}
Thus, $CP$ invariance requires $B_i=\bar B_i$ and $C_{ij}=C_{ji}$.\footnote{Although the $pp$ initial state is not $CP$ invariant, the unpolarized $gg$ and $q\bar q$ initial states entering our one-loop calculation are $CP$ invariant in their respective partonic center-of-mass frames~\cite{Bernreuther:2015yna}.} The six independent $CP$-odd combinations are the three polarization differences
\begin{align}
B_k^- &\equiv B_k-\bar B_k\,, &
B_r^- &\equiv B_r-\bar B_r\,, &
B_n^- &\equiv B_n-\bar B_n\,,
\label{eq:CP-odd-B}
\end{align}
and the three antisymmetric spin correlations
\begin{align}
C_{rk}^- &\equiv C_{rk}-C_{kr}\,, &
C_{nr}^- &\equiv C_{nr}-C_{rn}\,, &
C_{nk}^- &\equiv C_{nk}-C_{kn}\,.
\label{eq:CP-odd-C}
\end{align}

\begin{table}[t]
\centering
\small
\renewcommand{\arraystretch}{1.15}
\begin{tabular}{@{}lcccc@{}}
\toprule
Coefficients & $CP$ & $P$ & $T_N$
& \shortstack{$c_\phi\tilde c_\phi$\\contribution} \\
\midrule
$B_k^-,\; B_r^-$
    & Odd & Odd & Even & Absorptive \\
$C_{nr}^-,\; C_{nk}^-$
    & Odd & Odd & Odd & Dispersive \\
\midrule
$C_{rk}^-$
    & Odd & Even & Even & $0$ \\
$B_n^-$
    & Odd & Even & Odd & $0$ \\
\midrule
$C_{kk},\; C_{rr},\; C_{nn},\; C_{rk}^+$
    & Even & Even & Even & $0$ \\
$B_n^+$
    & Even & Even & Odd & $0$ \\
$B_k^+,\; B_r^+$
    & Even & Odd & Even & $0$ \\
$C_{nr}^+,\; C_{nk}^+$
    & Even & Odd & Odd & $0$ \\
\bottomrule
\end{tabular}
\caption{Discrete symmetry properties of the tomographic coefficients.  Horizontal rules separate the four $CP$-odd, $P$-odd combinations (top), the two $CP$-odd, $P$-even combinations (middle), and the nine $CP$-even combinations (bottom). The last column identifies the contributions proportional to $c_\phi\tilde c_\phi$ to the production density matrix, arising from the interference between the one-loop scalar and tree-level QCD amplitudes. The zeros in the middle and bottom blocks follow from $P$ and $CP$ selection rules, respectively, and refer only to this interference contribution, not to the full coefficients. We define $B_i^{\pm}\equiv B_i\pm\bar B_i$ and  $C_{ij}^{\pm}\equiv C_{ij}\pm C_{ji}$.}
\label{tab:discrete-symmetries}
\end{table}

Parity further resolves these structures. Since the spin basis is defined event by event from the production kinematics, the transformation properties of the spin projections follow from those of both the spin and the basis vectors. Under parity, the spin, being an axial vector, remains unchanged, $\vec s\to\vec s$.  In contrast, $\hat k$ and $\hat r$ are polar vectors, while $\hat n=\hat r\times\hat k$ is an axial vector. Therefore, the kinematically defined spin axes transform as 
\begin{align}
P:\qquad
\hat k\to-\hat k,\qquad
\hat r\to-\hat r,\qquad
\hat n\to\hat n.
\end{align}
Hence, the spin projections $\vec s\cdot\hat k$ and $\vec s\cdot\hat r$  are $P$-odd, whereas $\vec s\cdot\hat n$ is $P$-even. Among the six $CP$-odd structures in \Cref{eq:CP-odd-B,eq:CP-odd-C}, this implies that
\begin{align}
B_k^-\,,\qquad
B_r^-\,,\qquad
C_{nr}^-\,,\qquad
C_{nk}^-\,,
\label{eq:PoddCPodd}
\end{align}
are also $P$-odd, while
\begin{align}
B_n^-,\qquad
C_{rk}^-\,,
\label{eq:PevenCPodd}
\end{align}
are $P$-even. The one-loop amplitude proportional to $c_\phi\tilde c_\phi$ contains one $P$-even scalar insertion, $\bar{t} t$, and one $P$-odd pseudoscalar insertion, $\bar{t} i\gamma_5 t$, making it both $CP$-odd and $P$-odd. Thus, its interference with $CP$- and $P$-conserving tree-level QCD amplitudes can contribute only to the four tomographic combinations in~\autoref{eq:PoddCPodd}.

A further useful classification is obtained with naive time reversal $T_N$, defined as the reversal of all three-momenta and spins without interchanging initial and final states. In the present basis
\begin{align}
T_N:\qquad
\hat k\rightarrow-\hat k,
\qquad
\hat r\rightarrow-\hat r,
\qquad
\hat n\rightarrow\hat n,
\qquad
\vec s\rightarrow-\vec s.
\end{align}
The polarization differences $B_k^-$ and $B_r^-$ are $CP$-odd and $T_N$-even, whereas the antisymmetric spin correlations $C_{nr}^-$ and $C_{nk}^-$ are odd under both transformations. The former are thus $CPT_N$-odd and the latter $CPT_N$-even. In a $CPT$-invariant theory, nonvanishing polarization differences $B_k^-$ and $B_r^-$ require a relative absorptive phase between the interfering amplitudes. Since the tree-level QCD amplitudes have no absorptive parts, the required phase arises from the scalar-induced one-loop amplitudes. In particular, the opening of the $t\bar t$ cut generates an absorptive contribution even in the zero-width limit. At the order considered, the polarization differences and antisymmetric spin correlations thus provide complementary probes of the absorptive and dispersive parts of the underlying one-loop dynamics, respectively. The transformation properties of the tomographic coefficients are summarized in~\autoref{tab:discrete-symmetries}.

\section{Analysis}
\label{sec:ana}

We simulate top quark pair production at the LHC with $\sqrt{s}=13~\mathrm{TeV}$ in the lepton+jets final state
\begin{equation}
pp\to t\bar t\to
(b\ell^+\nu_\ell)(\bar b q\bar q')
\qquad\text{and}\qquad
pp\to t\bar t\to
(bq\bar q')(\bar b\ell^-\bar\nu_\ell),
\label{eq:ljets-process}
\end{equation}
with $\ell=e,\mu$. For $t\bar t$ production, we retain the leading QCD contribution of order $\alpha_s^2$ and the scalar-induced one-loop corrections of order $\alpha_s^2 c_\phi^2$, $\alpha_s^2 \tilde c_\phi^2$, or $\alpha_s^2 c_\phi \tilde c_\phi$. The top quark decay vertices are treated at tree-level in the SM, retaining spin correlations between production and decay. The scalar-induced correction to the squared matrix element is given by
\begin{equation}
\delta |\mathcal M|^2 =
2\,\mathrm{Re}\!\left[
\bigl(\mathcal M_{\mathrm{QCD}}^{(0)}\bigr)^*
\mathcal M_\phi^{(1)}
\right],
\qquad \phi=h,S,
\label{eq:scalar-interference}
\end{equation}
where $\mathcal M_{\mathrm{QCD}}^{(0)}$ is the tree-level QCD amplitude and $\mathcal M_\phi^{(1)}$ is the renormalized one-loop amplitude induced by the interaction in~\autoref{eq:Lag-S}, including the scalar-induced top quark self-energy corrections and the corresponding renormalization counterterms. 

The scalar-induced amplitude is implemented with momentum dependent form factors in a UFO model~\cite{Darme:2023jdn}. The form factors are derived using
\textsc{FeynArts}~\cite{Hahn:2000kx}, \textsc{FeynCalc}~\cite{Shtabovenko:2023idz}, and \textsc{FeynHelpers}~\cite{Shtabovenko:2016whf}, and expressed in terms of Passarino-Veltman functions evaluated numerically with \textsc{Collier}~\cite{Denner:2016kdg} at each phase-space point. The top quark mass and fields are renormalized in the on-shell scheme. The details of the calculation and implementation are presented in \autoref{app:1-loop}\footnote{We validate the spin-summed distributions in $m_{t\bar t}$ and $\Delta y_{t\bar t}$ against Ref.~\cite{Maltoni:2024wyh} and the Higgs-induced corrections to the production spin density matrix against Ref.~\cite{Erdogan:2026cbe}, which treats the top quarks as stable. Our implementation extends these studies by incorporating spin-correlated top quark decays in both the Higgs and light-scalar scenarios.} The UFO model is then used to generate parton level events with a modified version of \textsc{MadGraph5\_aMC@NLO}~3.7~\cite{Alwall:2014hca}. Weighted event samples are generated separately for the leading QCD contribution and $\delta |\mathcal{M}|^2$. We allow the top and antitop quarks to be off-shell, restricting their invariant masses to within $15\Gamma_t$ of $m_t$.\footnote{Approaching the kinematic endpoint $m_{t\bar t}\simeq 300~\mathrm{GeV}$ requires both top quarks to be off-shell. Even for $m_S=300~\mathrm{GeV}$ scenario, the differential rate is strongly suppressed for $m_{t\bar t}\lesssim 330~\mathrm{GeV}$.}

We use the NNPDF3.1 NNLO parton distribution functions~\cite{NNPDF:2017mvq}. Following the CMS analysis~\cite{CMS:2024zkc}, the renormalization and factorization scales are set to $\mu_R=\mu_F=(m_{T,t}+m_{T,\bar t})/2$, where $m_{T,i}=\sqrt{m_t^2+p_{T,i}^2}$ and $p_{T,i}$ is the transverse momentum of the top quark or antiquark evaluated in the $t\bar t$ rest frame. We use the input parameters
\begin{equation}
m_t=172.5~\mathrm{GeV},
\quad
\Gamma_t=1.50834~\mathrm{GeV},
\quad
m_h=125~\mathrm{GeV},
\quad
G_F=1.16639\times10^{-5}~\mathrm{GeV}^{-2}.
\label{eq:input}
\end{equation}
In~\autoref{sec:kin-tomo}, we study the scalar-induced corrections to the kinematic distributions and tomographic coefficients. In~\autoref{sec:analysis-stat}, we combine these corrections with the SM reference prediction and the
experimental covariance matrix from the CMS lepton+jets measurement~\cite{CMS:2024zkc} to derive the expected sensitivity at the LHC.

\subsection{Effects on Kinematics and Quantum Tomography}
\label{sec:kin-tomo}

\begin{figure}[!tb]
    \centering
    \includegraphics[width=0.45\textwidth]{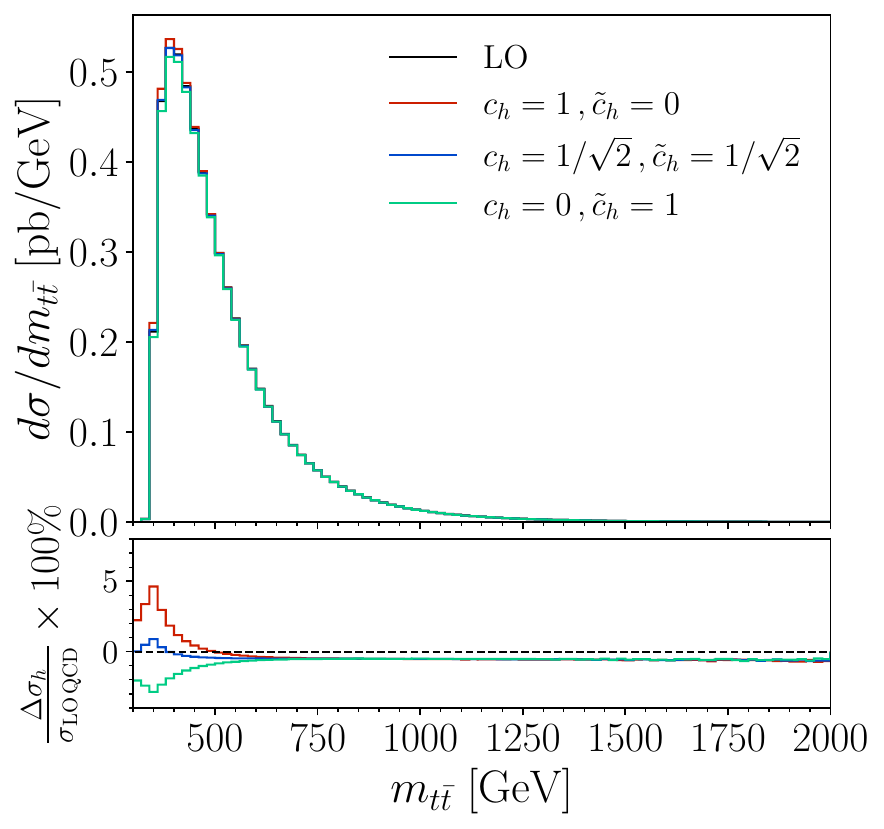}
    \includegraphics[width=0.45\textwidth]{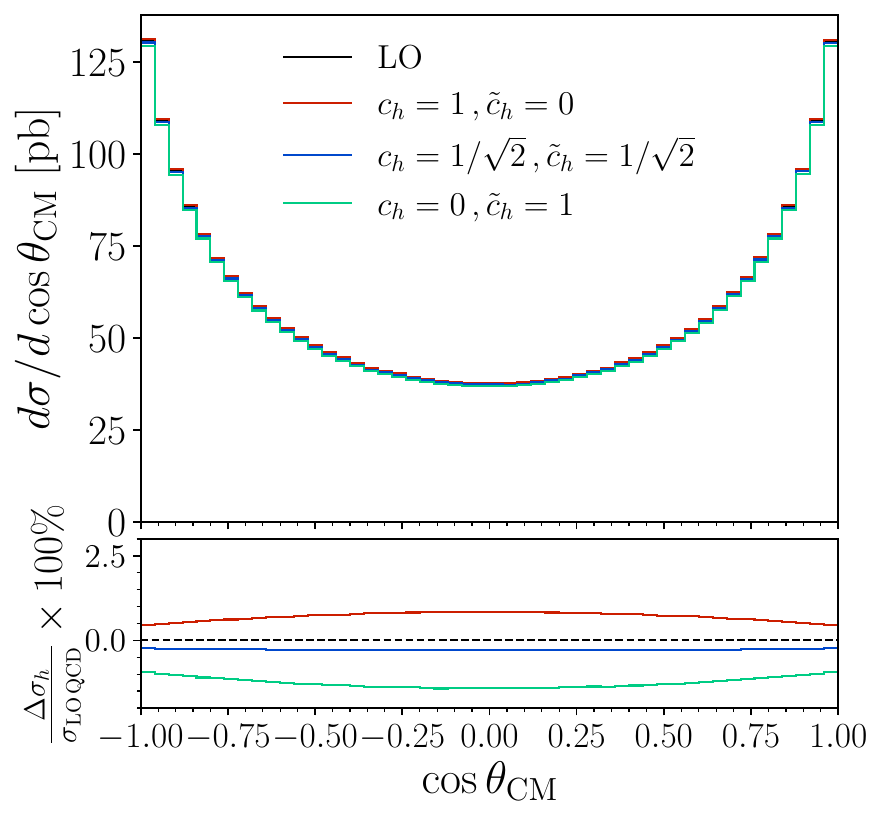} \\
    \includegraphics[width=0.45\textwidth]{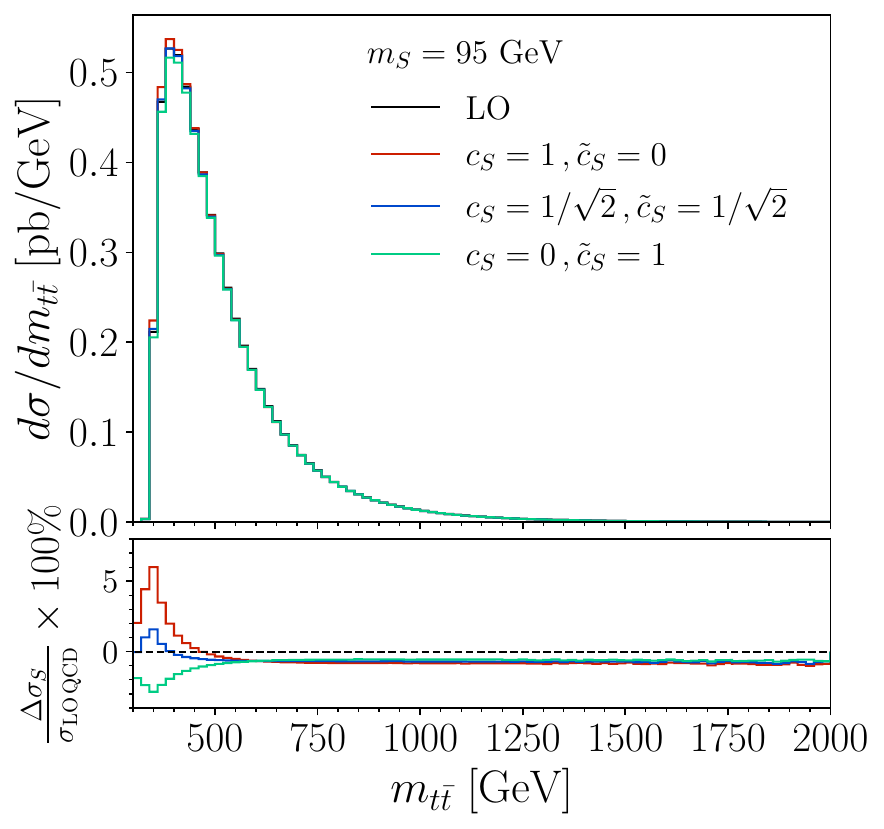}
    \includegraphics[width=0.45\textwidth]{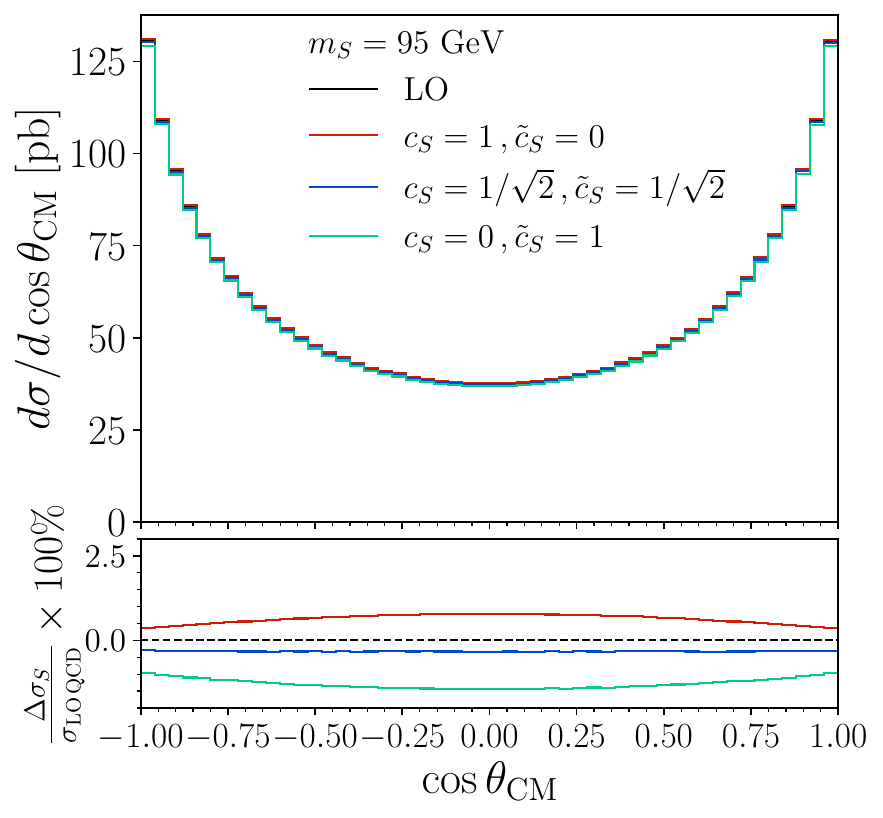}
\caption{Differential distributions of the top pair invariant mass, $m_{t\bar t}$ (left), and the scattering angle, $\cos\theta_{\rm CM}$ (right), accounting for the one-loop corrections from the Higgs boson $h$ (upper panels) and an additional scalar $S$ with $m_S=95~\mathrm{GeV}$ (lower panels). The LO QCD prediction (black) is compared with the predictions including the one-loop scalar contributions for $(c_\phi,\tilde c_\phi)=(1,0)$ (red), $(1/\sqrt{2},1/\sqrt{2})$ (blue), and $(0,1)$ (green). The ratio panels display the relative one-loop corrections with respect to LO QCD, $\Delta\sigma_\phi/\sigma_{\mathrm{LO\,QCD}}$.}
    \label{fig:mtt}
\end{figure}

\begin{table}[t]
    \centering
    \small
    \setlength{\tabcolsep}{6pt}
    \renewcommand{\arraystretch}{1.10}
    \begin{tabular}{@{}lrrrrr@{}}
        \toprule
        & & \multicolumn{4}{c}{Higgs-induced one-loop corrections} \\
        \cmidrule(lr){3-6}
        Coefficient & LO QCD
        & $(c_h,\tilde c_h)=(1,0)$
        & $(1/\sqrt{2},1/\sqrt{2})$
        & $(1/\sqrt{2},-1/\sqrt{2})$
        & $(0,1)$ \\
        \midrule
        $B_k$
        & $-0.0002(5)$ & $0.00000(1)$ & $0.003533(5)$ & $-0.003532(7)$ & $0.00000(1)$ \\
        $\bar B_k$
        & $-0.0002(5)$ & $0.00000(1)$ & $-0.003534(9)$ & $0.003526(7)$ & $0.00000(1)$ \\
        $B_r$
        & $0.0005(5)$ & $-0.000005(7)$ & $-0.000709(8)$ & $0.000710(8)$ & $0.00001(1)$ \\
        $\bar B_r$
        & $-0.0008(5)$ & $0.00001(1)$ & $0.000710(6)$ & $-0.00071(1)$ & $-0.000007(4)$ \\
        $B_n$
        & $-0.0008(5)$ & $-0.000843(8)$ & $-0.000360(8)$ & $-0.000356(8)$ & $0.000136(9)$ \\
        $\bar B_n$
        & $-0.0004(5)$ & $-0.00086(1)$ & $-0.00037(1)$ & $-0.000379(6)$ & $0.00012(1)$ \\
        \addlinespace[3pt]
         $C_{kk}$
        & $0.320(1)$ & $0.00053(4)$ & $-0.00275(2)$ & $-0.00275(3)$ & $-0.00608(3)$ \\
        $C_{rr}$
        & $0.003(1)$ & $0.00576(2)$ & $-0.00219(2)$ & $-0.00222(2)$ & $-0.01031(3)$ \\
        $C_{nn}$
        & $0.333(1)$ & $0.00563(2)$ & $-0.00078(2)$ & $-0.00076(2)$ & $-0.00729(2)$ \\
        \addlinespace[3pt]
        $C_{rk}$
        & $-0.118(1)$ & $0.00055(2)$ & $-0.00052(2)$ & $-0.00052(1)$ & $-0.00160(2)$ \\
        $C_{kr}$
        & $-0.116(1)$ & $0.00054(1)$ & $-0.00053(1)$ & $-0.00053(1)$ & $-0.00162(1)$ \\
        $C_{nr}$
        & $0.002(1)$ & $0.00000(2)$ & $-0.00562(1)$ & $0.00564(2)$ & $0.00001(2)$ \\
        $C_{rn}$
        & $-0.001(1)$ & $0.00002(2)$ & $0.00564(2)$ & $-0.00563(1)$ & $-0.00001(3)$ \\
        $C_{nk}$
        & $0.001(1)$ & $-0.00004(2)$ & $-0.00097(2)$ & $0.00093(1)$ & $0.00003(2)$ \\
        $C_{kn}$
        & $-0.001(1)$ & $0.00003(2)$ & $0.00098(1)$ & $-0.00095(1)$ & $0.00000(2)$ \\
        \midrule
        \multicolumn{6}{l}{$CP$-odd, $P$-odd} \\
        \addlinespace[2pt]
        $B_k^-$
        & $0.0000(8)$ & $0.00001(2)$ & $0.00707(1)$ & $-0.00706(1)$ & $0.00000(2)$ \\
        $B_r^-$
        & $0.0013(8)$ & $-0.00001(1)$ & $-0.001418(8)$ & $0.00142(2)$ & $0.00001(1)$ \\
        $C_{nr}^-$
        & $0.002(2)$ & $-0.00002(3)$ & $-0.01127(2)$ & $0.01127(2)$ & $0.00002(2)$ \\
        $C_{nk}^-$
        & $0.002(2)$ & $-0.00007(3)$ & $-0.00195(2)$ & $0.00188(1)$ & $0.00003(4)$ \\
        \midrule
        \multicolumn{6}{l}{$CP$-odd, $P$-even} \\
        \addlinespace[2pt]
        $B_n^-$
        & $-0.0004(8)$ & $0.00002(1)$ & $0.00001(1)$ & $0.000023(9)$ & $0.00001(1)$ \\
        $C_{rk}^-$
        & $-0.002(2)$ & $0.00001(3)$ & $0.00001(2)$ & $0.00001(2)$ & $0.00002(3)$ \\
        \bottomrule
    \end{tabular}
    \caption{Inclusive polarization and spin correlation coefficients for $pp\to t\bar t$ at $\sqrt{s}=13$~TeV. We present the LO QCD predictions (second column) and the Higgs-induced one-loop shifts relative to LO QCD for four benchmark choices of $(c_h,\tilde c_h)$ (last four columns). The upper block contains the fifteen independent coefficients and the lower blocks give the six $CP$-odd  combinations, $B_i^-=B_i-\bar B_i$ and $C_{ij}^-=C_{ij}-C_{ji}$,  grouped by parity. Numbers in parentheses denote Monte Carlo integration  uncertainties in the last quoted digits.}
    \label{tab:ttCoeffs}
\end{table}

\begin{table}[t]
    \centering
    \small
    \setlength{\tabcolsep}{6pt}
    \renewcommand{\arraystretch}{1.10}
    \begin{tabular}{@{}lrrrrr@{}}
        \toprule
        & & \multicolumn{4}{c}{$S$-induced one-loop corrections} \\
        \cmidrule(lr){3-6}
        Coefficient & LO QCD
        & $(c_S,\tilde c_S)=(1,0)$
        & $(1/\sqrt{2},1/\sqrt{2})$
        & $(1/\sqrt{2},-1/\sqrt{2})$
        & $(0,1)$ \\
        \midrule
        $B_k$
        & $-0.0002(5)$ & $0.00001(1)$ & $0.00401(1)$ & $-0.003988(7)$ & $0.00002(1)$ \\
        $\bar B_k$
        & $-0.0002(5)$ & $-0.00001(1)$ & $-0.004000(8)$ & $0.003972(8)$ & $-0.00001(1)$ \\
        $B_r$
        & $0.0005(5)$ & $-0.00002(2)$ & $-0.000866(8)$ & $0.00085(1)$ & $0.00000(1)$ \\
        $\bar B_r$
        & $-0.0008(5)$ & $0.00001(1)$ & $0.00084(1)$ & $-0.000838(6)$ & $0.00000(1)$ \\
        $B_n$
        & $-0.0008(5)$ & $-0.00102(1)$ & $-0.000435(7)$ & $-0.000452(8)$ & $0.00014(1)$ \\
        $\bar B_n$
        & $-0.0004(5)$ & $-0.00104(1)$ & $-0.000463(8)$ & $-0.000458(9)$ & $0.000129(8)$ \\
        \addlinespace[3pt]
        $C_{kk}$
        & $0.320(1)$ & $0.00071(4)$ & $-0.00259(1)$ & $-0.00255(2)$ & $-0.00591(3)$ \\
        $C_{rr}$
        & $0.003(1)$ & $0.00596(2)$ & $-0.00207(2)$ & $-0.00211(2)$ & $-0.01029(3)$ \\
        $C_{nn}$
        & $0.333(1)$ & $0.00570(3)$ & $-0.00078(2)$ & $-0.00078(2)$ & $-0.00738(3)$ \\
        \addlinespace[3pt]
        $C_{rk}$
        & $-0.118(1)$ & $0.00065(3)$ & $-0.00052(2)$ & $-0.00049(2)$ & $-0.00168(2)$ \\
        $C_{kr}$
        & $-0.116(1)$ & $0.00063(2)$ & $-0.000488(9)$ & $-0.00053(1)$ & $-0.00167(1)$ \\
        $C_{nr}$
        & $0.002(1)$ & $-0.00003(2)$ & $-0.00555(2)$ & $0.00549(2)$ & $-0.00001(2)$ \\
        $C_{rn}$
        & $-0.001(1)$ & $0.00003(1)$ & $0.00553(1)$ & $-0.00551(2)$ & $-0.00001(3)$ \\
        $C_{nk}$
        & $0.001(1)$ & $-0.00003(3)$ & $-0.00113(2)$ & $0.00111(3)$ & $0.00000(3)$ \\
        $C_{kn}$
        & $-0.001(1)$ & $0.00004(2)$ & $0.00115(2)$ & $-0.00111(1)$ & $-0.00002(2)$ \\
        \midrule
        \multicolumn{6}{l}{$CP$-odd, $P$-odd} \\
        \addlinespace[2pt]
        $B_k^-$
        & $0.0000(8)$ & $0.00002(2)$ & $0.00801(2)$ & $-0.00796(1)$ & $0.00003(2)$ \\
        $B_r^-$
        & $0.0013(8)$ & $-0.00002(2)$ & $-0.001709(8)$ & $0.00169(1)$ & $0.00000(2)$ \\
        $C_{nr}^-$
        & $0.002(2)$ & $-0.00005(2)$ & $-0.01109(2)$ & $0.01100(3)$ & $0.00000(3)$ \\
        $C_{nk}^-$
        & $0.002(2)$ & $-0.00007(3)$ & $-0.00228(2)$ & $0.00222(3)$ & $0.00002(4)$ \\
        \midrule
        \multicolumn{6}{l}{$CP$-odd, $P$-even} \\
        \addlinespace[2pt]
        $B_n^-$
        & $-0.0004(8)$ & $0.00002(1)$ & $0.00003(1)$ & $0.00001(1)$ & $0.00001(2)$ \\
        $C_{rk}^-$
        & $-0.002(2)$ & $0.00002(4)$ & $-0.00003(2)$ & $0.00004(2)$ & $-0.00001(2)$ \\
        \bottomrule
    \end{tabular}
    \caption{Inclusive polarization and spin correlation coefficients for $pp\to t\bar{t}$ at $\sqrt{s}=13$~TeV. We present the LO QCD predictions (second column) and the $S$-induced one-loop shifts relative to LO QCD for four benchmark choices of $(c_S,\tilde c_S)$ with $m_S=95~\mathrm{GeV}$ (last four columns). The notation and conventions follow~\autoref{tab:ttCoeffs}.}
    \label{tab:ttCoeffs_95GeV}
\end{table}

\begin{figure}[!th]
    \centering
    \includegraphics[width=0.328\textwidth]{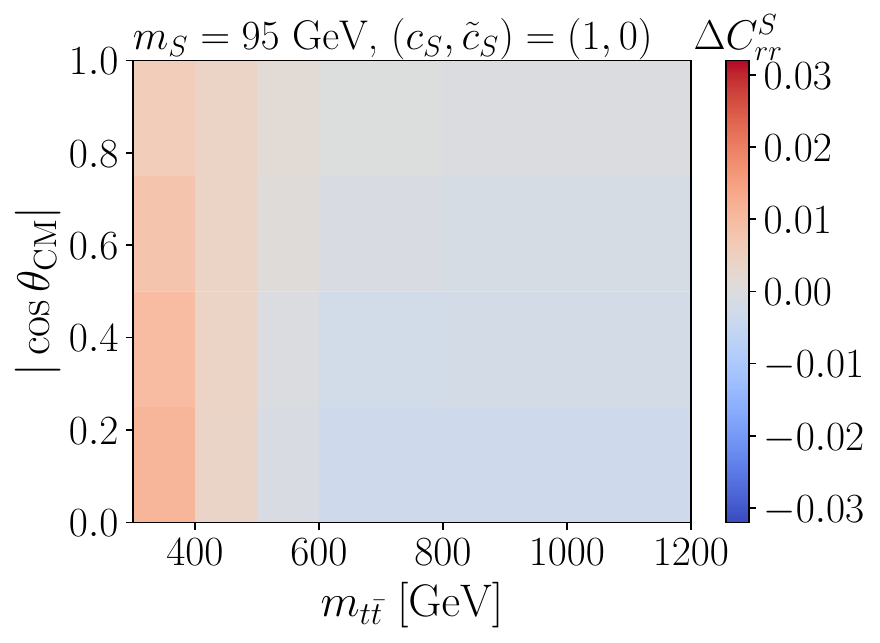}
    \includegraphics[width=0.328\textwidth]{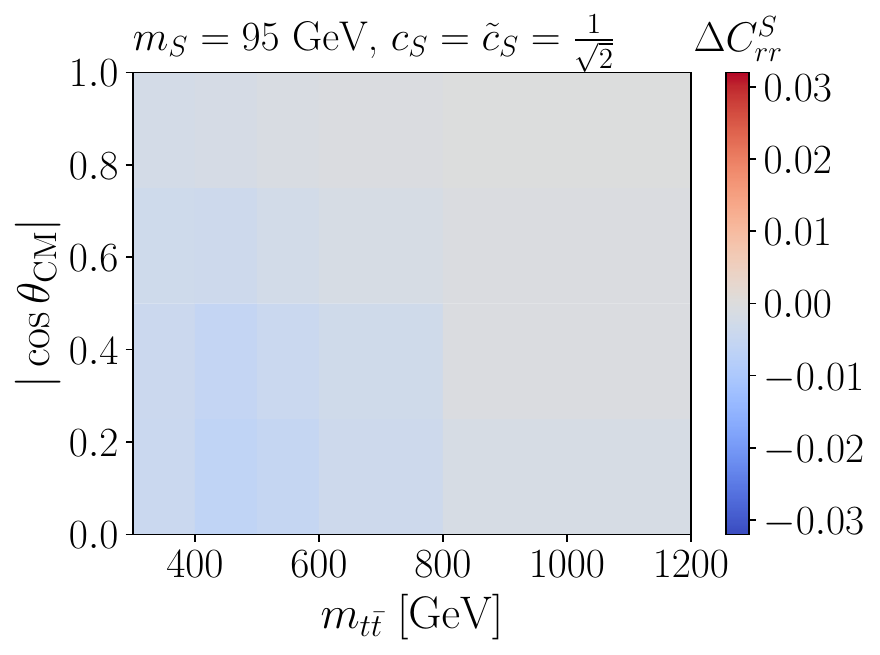}
    \includegraphics[width=0.328\textwidth]{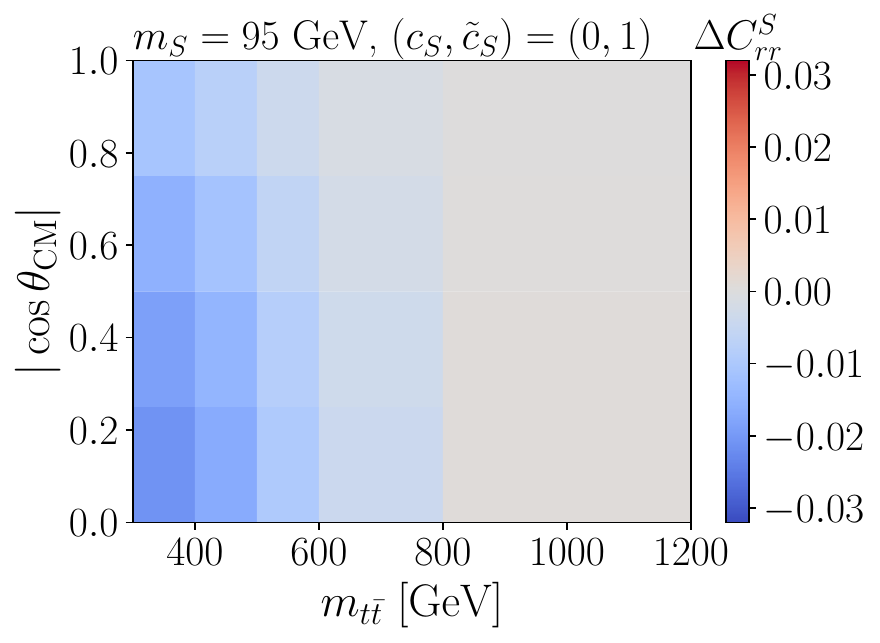} \\ 
     \caption{Scalar induced corrections to the spin correlation coefficient $C_{rr}$ in the $(m_{t\bar t},|\cos\theta_{\rm CM}|)$ plane for $m_S=95~\mathrm{GeV}$. The corrections are defined as $\Delta C_{rr}^{S}\equiv C_{rr}^{\mathrm{LO\,QCD}+S}-C_{rr}^{\mathrm{LO\,QCD}}$. The panels correspond to $(c_S,\tilde c_S)=(1,0)$ (left), $(1/\sqrt{2},1/\sqrt{2})$ (center), and $(0,1)$ (right).}
    \label{fig:Crr_scalar}
\end{figure}

\begin{figure}[!th]
    \centering
    \includegraphics[width=0.45\textwidth]{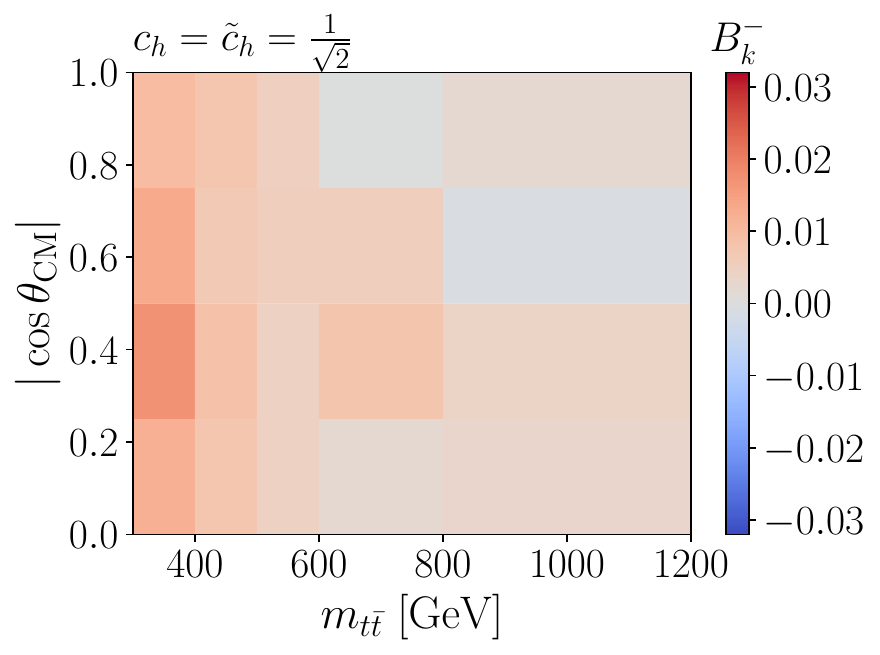}
    \includegraphics[width=0.45\textwidth]{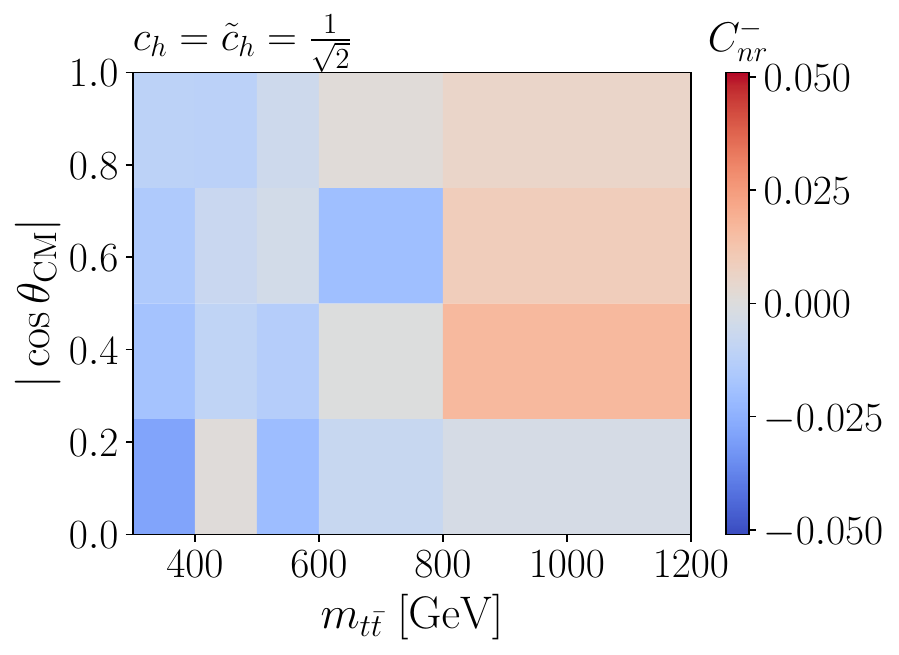} \\
    \caption{Kinematic dependence of the $CP$-odd polarization difference $B_k^-=B_k-\bar B_k$ (left) and antisymmetric spin correlation $C_{nr}^-=C_{nr}-C_{rn}$ (right) in the $(m_{t\bar t},|\cos\theta_{\mathrm{CM}}|)$ plane. We show the one-loop Higgs contributions for the mixed benchmark $c_h=\tilde c_h=1/\sqrt{2}$.}
    \label{fig:DeltaCPV_1}
\end{figure}

To isolate the effects of the scalar interactions, we compare the LO QCD prediction with that obtained after including the one-loop correction in~\autoref{eq:scalar-interference}, considering the Higgs boson and the additional scalar separately. The tomographic coefficients are extracted from the combined production density matrix, normalized to the corresponding cross section.

In~\autoref{fig:mtt}, we present the top quark pair invariant mass $m_{t\bar t}$ and scattering angle $\cos\theta_{\mathrm{CM}}$ distributions, including the one-loop corrections induced by the Higgs boson (upper panels) and an additional scalar with benchmark mass $m_S=95~\mathrm{GeV}$ (lower panels). Near the $t\bar t$ threshold, the pure scalar interaction enhances the production rate, partly due to the attractive Yukawa interaction between the slowly moving top and antitop~\cite{Kuhn:2013zoa}, whereas the pure pseudoscalar correction is negative. Since the scalar-pseudoscalar interference proportional to $c_\phi\tilde c_\phi$ vanishes upon summing over spins, the one-loop correction for mixed benchmarks $(c_\phi,\tilde c_\phi)=(1/\sqrt{2},\pm1/\sqrt{2})$ is just the arithmetic mean of the pure scalar and pseudoscalar corrections. Their opposite signs near threshold lead to a partial cancellation, reducing the sensitivity of the differential rate to mixed scalar-pseudoscalar interactions. At larger invariant masses, the scalar correction also becomes negative, and both contributions suppress the production rate.

In Tables~\ref{tab:ttCoeffs} and \ref{tab:ttCoeffs_95GeV}, we present the inclusive polarization and spin correlation coefficients at LO in QCD, together with the one-loop shifts induced by the Higgs boson and the additional scalar, respectively. The partial cancellation between the scalar and pseudoscalar contributions to the spin-summed cross section generally does not extend to the production density matrix. In particular, the $CP$-even tomographic coefficients probe the contributions proportional to $c_\phi^2$ and $\tilde c_\phi^2$, which can partially cancel in the spin-summed cross section while producing distinct spin correlations. This is illustrated by $C_{rr}$ and $C_{kk}$, where the pure scalar and pseudoscalar benchmarks induce shifts of opposite signs relative to LO QCD. The kinematic dependence of these corrections is illustrated for $m_S=95~$GeV in \autoref{fig:Crr_scalar}, displaying $\Delta C_{rr}^{S}\equiv C_{rr}^{\mathrm{LO\,QCD}+S}-C_{rr}^{\mathrm{LO\,QCD}}$ in the $(m_{t\bar t},|\cos\theta_{\mathrm{CM}}|)$ plane. Near the $t\bar t$ threshold, the pure scalar interaction, $(c_S,\tilde c_S)=(1,0)$, increases $C_{rr}$, whereas the pure pseudoscalar interaction, $(c_S,\tilde c_S)=(0,1)$, decreases it. Both effects are most pronounced for central production. At larger invariant masses, the scalar correction changes sign and becomes slightly negative, while the pseudoscalar correction remains
predominantly negative.

The four $CP$-odd, $P$-odd combinations in~\autoref{eq:PoddCPodd} probe the scalar-pseudoscalar interference proportional to $c_\phi\tilde c_\phi$, which vanishes upon summing over the top and antitop spins. Reversing the relative sign of the two couplings flips the sign of all four contributions while leaving the differential rate and the $CP$-even spin coefficients unchanged. As shown in Tables~\ref{tab:ttCoeffs}
and~\ref{tab:ttCoeffs_95GeV}, the largest inclusive effects arise in $B_k^-$ and $C_{nr}^-$ for both the Higgs boson and the additional scalar. The one-loop shifts in the two $CP$-odd, $P$-even combinations, $B_n^-$ and $C_{rk}^-$, are consistent with zero within the Monte Carlo uncertainties, in agreement with the selection rules in~\autoref{tab:discrete-symmetries}.

In~\autoref{fig:DeltaCPV_1}, we present the kinematic dependence of $B_k^-$ and $C_{nr}^-$ for the mixed Higgs benchmark, $(c_h,\tilde c_h)=(1/\sqrt{2},1/\sqrt{2})$. As discussed in~\autoref{sec:symm}, these observables probe the absorptive and dispersive parts of the Higgs-induced one-loop amplitudes, respectively. The polarization difference $B_k^-$ is enhanced near the $t\bar t$ threshold. In the same region, $C_{nr}^-$ is sizable and negative. At larger invariant masses, it becomes positive at intermediate scattering angles, leading to partial cancellations upon phase-space integration. We find a similar kinematic dependence for the additional scalar scenario with $m_S=95~\mathrm{GeV}$.

The different invariant mass dependence of the scalar and pseudoscalar corrections to the rate, together with the pronounced kinematic dependence of the spin observables,
motivates retaining the $(m_{t\bar t},|\cos\theta_{\mathrm{CM}}|)$ dependence of both the differential rate and the tomographic coefficients in~\autoref{sec:analysis-stat}.

\subsection{Expected Sensitivity at the LHC and HL-LHC}
\label{sec:analysis-stat}

In view of the partial cancellations discussed in~\autoref{sec:kin-tomo}, we study the sensitivity to $(c_\phi,\tilde c_\phi)$ using the differential rate alone and in combination with the spin observables. We follow the CMS lepton+jets analysis~\cite{CMS:2024zkc}, with twelve bins defined by
\begin{equation}
\begin{aligned}
m_{t\bar t}:\;&\{300,400,600,800,13000\}~\mathrm{GeV},\\
|\cos\theta_{\mathrm{CM}}|:\;&\{0,0.4,0.7,1\}.
\end{aligned}
\label{eq:sensitivity-binning}
\end{equation}
In each bin $a$, CMS extracts the fifteen spin coefficients of~\autoref{eq:rhott} and the ratio of the fitted to the prefit $t\bar t$ yield at the generator level. We denote this
signal strength by $\mu_a$ and write
\begin{equation}
\mu_a=\frac{\sigma_a}{\sigma_a^{\mathrm{QCD}}},
\qquad
Q_a=\frac{N_{Q,a}}{\sigma_a},
\qquad
Q_a\in\{B_{i,a},\bar B_{i,a},C_{ij,a}\}.
\label{eq:sensitivity-sm-rate}
\end{equation}
Here $\sigma_a^{\mathrm{QCD}}$ and $Q_a^{\mathrm{QCD}}$ denote the bin cross section and spin coefficients, respectively, from the nominal \textsc{Powheg}+\textsc{Pythia8} simulation used by CMS. The $t\bar t$ sample is generated at NLO in QCD matched to a parton shower and normalized to the inclusive NNLO+NNLL QCD cross section of $832~\mathrm{pb}$~\cite{CMS:2024zkc,Czakon:2011xx,Alioli:2010xd,Sjostrand:2007gs}. The sum of the signed event weights of~\autoref{eq:scalar-interference} in bin $a$ gives the one-loop correction $\delta\sigma_a^\phi$. To obtain $\delta N_{Q,a}^\phi$, we take the difference between the sums of weights in the two angular regions of Eqs.~\eqref{eq:B-coef}--\eqref{eq:C-coef}.

Following the multiplicative prescription for the differential rate~\cite{CMS:2020djy,ATLAS:2025ciy,Maltoni:2024wyh}, we rescale $\delta\sigma_a^\phi$ by the ratio $K_a=\sigma_a^{\mathrm{QCD}}/\sigma_a^{\mathrm{LO\,QCD}}$ of the nominal CMS prediction to our LO QCD result. As a factorization approximation, we apply the same $K_a$ to $\delta N_{Q,a}^\phi$. Our SM prediction includes the Higgs correction to both quantities
\begin{equation}
\sigma_a^{\mathrm{SM}}=\sigma_a^{\mathrm{QCD}}+K_a\,\delta\sigma_a^h(1,0),
\qquad
N_{Q,a}^{\mathrm{SM}}=\sigma_a^{\mathrm{QCD}}Q_a^{\mathrm{QCD}}
+K_a\,\delta N_{Q,a}^h(1,0).
\label{eq:sensitivity-sm}
\end{equation}
Thus, $\mu_a^{\mathrm{QCD}}=1$ by construction, while $\mu_a^{\mathrm{SM}}=1+\delta\sigma_a^h(1,0)/\sigma_a^{\mathrm{LO\,QCD}}$.

Varying the Higgs-top coupling replaces the SM Higgs contribution, whereas introducing $S$ leaves it unchanged. Before rescaling by $K_a$, the shifts in the rate relative to the SM are
\begin{align}
\Delta\sigma_a^h=\delta\sigma_a^h(c_h,\tilde c_h)-\delta\sigma_a^h(1,0),\qquad
\Delta\sigma_a^S=\delta\sigma_a^S(c_S,\tilde c_S).
\label{eq:sensitivity-hs-shift}
\end{align}
The same relations hold for $\Delta N_{Q,a}^\phi$ upon replacing $\delta\sigma_a^\phi$ by $\delta N_{Q,a}^\phi$. The signal strength is normalized to the nominal CMS rate, whereas the spin coefficients are normalized to the corrected bin cross section. Hence,
\begin{equation}
\mu_a^\phi=
\frac{\sigma_a^{\mathrm{SM}}+K_a\,\Delta\sigma_a^\phi}
     {\sigma_a^{\mathrm{QCD}}},
\qquad
Q_a^\phi=
\frac{N_{Q,a}^{\mathrm{SM}}+K_a\,\Delta N_{Q,a}^\phi}
     {\sigma_a^{\mathrm{SM}}+K_a\,\Delta\sigma_a^\phi}.
\label{eq:sensitivity-spin-coefficient}
\end{equation}
Expanding to first order in the scalar-induced corrections, we find
\begin{equation}
\mu_a^\phi-\mu_a^{\mathrm{SM}}
=\frac{\Delta\sigma_a^\phi}{\sigma_a^{\mathrm{LO\,QCD}}},
\qquad
Q_a^\phi-Q_a^{\mathrm{SM}}
=\frac{\Delta N_{Q,a}^\phi-Q_a^{\mathrm{QCD}}\Delta\sigma_a^\phi}
       {\sigma_a^{\mathrm{LO\,QCD}}}.
\label{eq:sensitivity-shifts}
\end{equation}
The common $K$-factor cancels in both expressions. Only $Q_a^{\mathrm{QCD}}$ enters the normalization term, since the SM Higgs correction to $Q_a$ would multiply the one-loop shift $\Delta\sigma_a^\phi$.

Denoting by $\mathbf Q_a$ the vector of spin coefficients in bin $a$, we consider
\begin{equation}
\mathbf O_{\mathrm{rate}}=(\mu_1,\ldots,\mu_{12})^T,\qquad
\mathbf O_{\mathrm{rate+QT}}=
(\mathbf O_{\mathrm{rate}}^T,\mathbf Q_1^T,\ldots,\mathbf Q_{12}^T)^T.
\label{eq:sensitivity-observables}
\end{equation}
To assess the gain in sensitivity from the $CP$-odd observables, we include in $\mathbf Q_a$ either the nine $CP$-even combinations $B_i^+$, $C_{ii}$, $C_{nr}^+$, $C_{rk}^+$ and $C_{nk}^+$ or all fifteen spin coefficients. Including the spin information thus increases the number of observables from $12$ for the differential rate alone to $120$ and $192$, respectively.

We set the central values to the SM predictions and evaluate
\begin{equation}
\chi^2_\phi=(\mathbf O_\phi-\mathbf O_{\mathrm{SM}})^T
V^{-1}(\mathbf O_\phi-\mathbf O_{\mathrm{SM}}).
\label{eq:sensitivity-chi2}
\end{equation}
We express the CMS covariance matrix~\cite{CMS:2024zkc} in the basis of each fit, using the conventions for $B_i^\pm$ and $C_{ij}^\pm$ in~\autoref{tab:discrete-symmetries}, and select the corresponding submatrix $V$ before inversion.\footnote{While the nominal \textsc{Powheg}+\textsc{Pythia8} simulation used in the CMS lepton+jets analysis does not include a separate toponium contribution~\cite{Aguilar-Saavedra:2024mnm,CMS:2025kzt,ATLAS:2026dbe,CMS:2026ani}, CMS estimates the associated modeling uncertainty by adding a pseudoscalar $\eta_t$ sample as a systematic variation of the fit~\cite{CMS:2024zkc}. This uncertainty enters our analysis through the experimental covariance matrix $V$ provided by CMS. Note that these $CP$-conserving QCD effects can modify the differential rate and the $CP$-even spin correlations but cannot by themselves generate the $CP$-odd combinations in~\autoref{eq:PoddCPodd}.} For higher-luminosity projections at $\sqrt{s}=13~\mathrm{TeV}$, we make the optimistic assumption that the full covariance matrix scales inversely with the integrated luminosity, preserving the CMS correlation matrix. Within the Gaussian approximation, we define nominal $68\%$ ($95\%$) confidence regions using $\Delta\chi^2\equiv\chi^2-\chi^2_{\mathrm{min}}\leq 2.30$ ($5.99$) for the simultaneous determination of two couplings and $\Delta\chi^2\leq 1.00$ ($3.84$) for one-parameter scans.

\begin{figure}[!tb]
    \centering
    \includegraphics[width=0.49\textwidth]{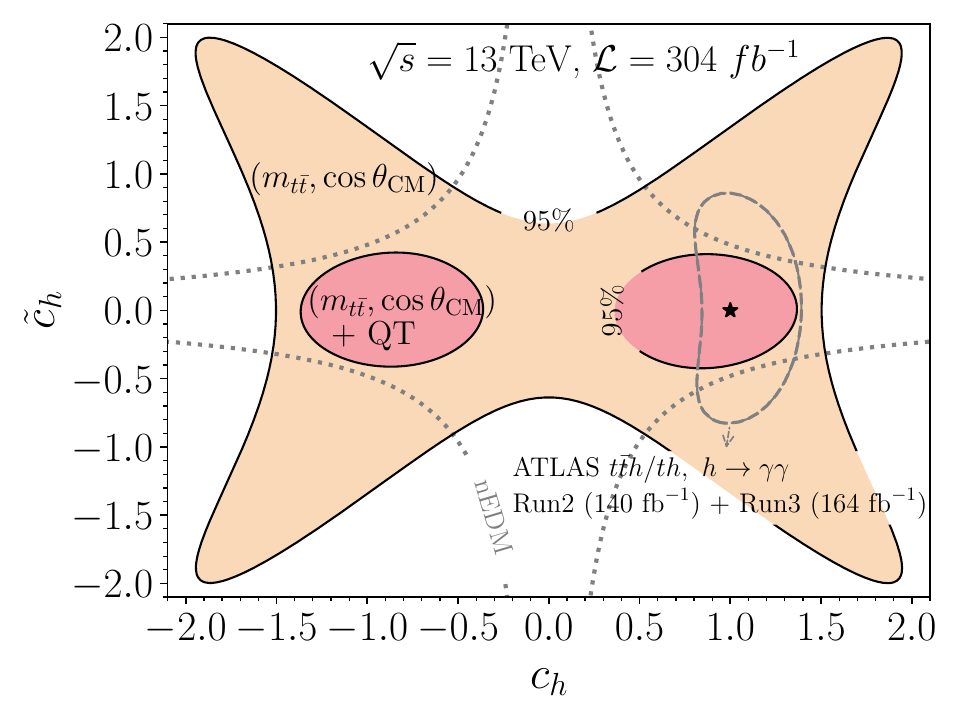}
    \includegraphics[width=0.49\textwidth]{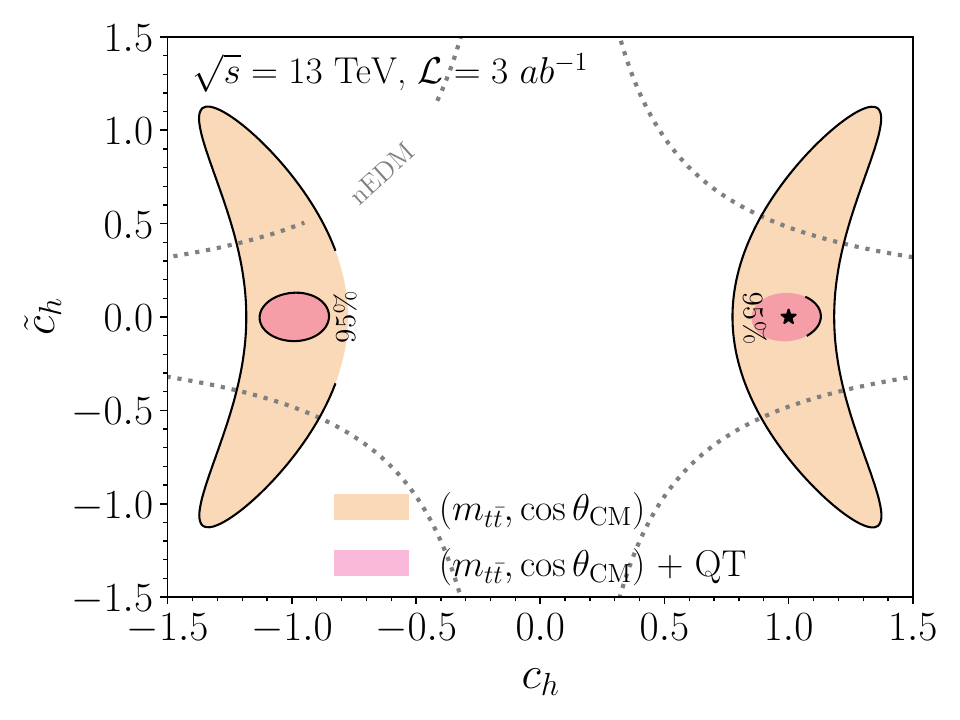}
    \caption{Expected $95\%$ CL allowed regions for the Higgs-top couplings $(c_h,\tilde c_h)$ at $\sqrt{s}=13~\mathrm{TeV}$, assuming integrated luminosities of $\mathcal{L}=304~\mathrm{fb}^{-1}$ (left panel) and $3~\mathrm{ab}^{-1}$ (right panel). We show the sensitivity obtained from the differential rate in the $(m_{t\bar t},|\cos\theta_{\mathrm{CM}}|)$ plane alone (orange) and in combination with all fifteen tomographic coefficients in each kinematic bin (red). For comparison, the dashed contour in the left panel displays the observed ATLAS $95\%$ CL constraint from associated $t\bar t h$ and $th$ production with $h\to\gamma\gamma$, combining Run~2 ($140~\mathrm{fb}^{-1}$) and Run~3 ($164~\mathrm{fb}^{-1}$) data, corresponding to a total of $304~\mathrm{fb}^{-1}$~\cite{ATLAS:2026dao}. The dotted curves correspond to the neutron EDM bound of~\autoref{eq:edm_bound}, evaluated with the central hadronic inputs. The star ($\star$) denotes the SM point $(c_h,\tilde c_h)=(1,0)$.}
    \label{fig:chi2_125}
\end{figure}

In \autoref{fig:chi2_125}, we show the expected sensitivity to the Higgs-top couplings at $\sqrt{s}=13\,\mathrm{TeV}$ for integrated luminosities of $304\,\mathrm{fb}^{-1}$ (left panel) and $3\,\mathrm{ab}^{-1}$ (right panel). The orange area displays the 95\% CL allowed region using only the signal strength information. The elongated branches in this region are due to the cancellation between the scalar and pseudoscalar couplings, which contribute to the differential rate as $\Delta\sigma_a^h=(c_h^2-1)\,\delta\sigma_a^h(1,0)+\tilde{c}_h^2\,\delta\sigma_a^h(0,1)$. Near threshold, the positive scalar correction can compensate for the negative pseudoscalar contribution if $|c_h|>1$. At larger $m_{t\bar t}$, the scalar correction changes sign and both terms suppress the rate, limiting the cancellation across bins. The impact of tomography is particularly pronounced along these branches. The same increase in $|c_h|$ that compensates for a larger $\tilde{c}_h$ in the rate enhances the scalar-pseudoscalar interference in the CP-odd observables. The CP-even spin coefficients further constrain the two couplings by probing different combinations of $c_h^2-1$ and $\tilde{c}_h^2$. For $304~\mathrm{fb}^{-1}$, the maximum $|\tilde c_h|$ within the joint $95\%$~CL region decreases from approximately $2.0$ to $0.42$ upon including tomography. For comparison, the left panel of~\autoref{fig:chi2_125} shows the observed ATLAS constraint from $t\bar t h$ and $th$ production with $h\to\gamma\gamma$, combining $140~\mathrm{fb}^{-1}$ at $13~\mathrm{TeV}$ and $164~\mathrm{fb}^{-1}$ at $13.6~\mathrm{TeV}$~\cite{ATLAS:2026dao}. We find that the expected sensitivity to $\tilde c_h$ from $t\bar t$ production with tomography is already more constraining than the ATLAS result, while the direct measurement yields a stronger constraint on $c_h$. Four-top production also probes the Higgs-top interaction through tree-level Higgs exchange, which induces quadratic and quartic terms in $c_h$ and $\tilde c_h$ in the inclusive cross section~\cite{CMS:2019rvj,ATLAS:2023ajo,CMS:2026zfh}.  For the Higgs scalar these are significantly less sensitive than the result from Ref.~\cite{ATLAS:2026dao}, so we do not display them in \autoref{fig:chi2_125}.

At the HL-LHC, the allowed region splits into two branches around $(c_h,\tilde c_h)=(\pm1,0)$. Since the Higgs-top coupling enters twice in the one-loop amplitude, the simultaneous sign flip $(c_h,\tilde c_h)\to(-c_h,-\tilde c_h)$ leaves the $t\bar t$ rate and spin coefficients unchanged.\footnote{In the $CP$-even limit, an independent ATLAS analysis of the Higgs couplings in the $h\to\gamma\gamma$ channel disfavors $c_h<0$ by at least $6.7\sigma$, assuming SM values for the other tree-level Higgs couplings and only SM particles in the $gg\to h$ and $h\to\gamma\gamma$ loops~\cite{ATLAS:2022tnm}.} At $3~\mathrm{ab}^{-1}$, the maximum $|\alpha|$ on the SM branch of the joint $95\%$~CL region, with $\kappa_t$ free, decreases from approximately $41^\circ$ to $7.6^\circ$ upon including tomography.

The dotted curves in~\autoref{fig:chi2_125} display the neutron EDM constraint on $c_h\tilde c_h$. For SM-like Higgs couplings to light fermions, two-loop Barr--Zee contributions yield considerably stronger bounds on $\tilde c_h$, particularly from the electron EDM~\cite{Brod:2013cka,Brod:2023wsh,Roussy:2022cmp}. The interpretation of these bounds, however, relies on assumptions about the strength and $CP$ structure of the corresponding Yukawa couplings. To minimize this dependence, we follow Ref.~\cite{Brod:2013cka} and isolate the two-loop top quark contribution to the Weinberg operator, assuming that additional contributions involving Higgs couplings to lighter fermions are subleading. For more details, see~\autoref{app:edm}. Its matching coefficient probes the same coupling combination $c_h\tilde c_h$ as the four $CP$-odd tomographic coefficients in~\autoref{eq:PoddCPodd}.  For the central hadronic inputs of~\autoref{tab:edm}, we obtain $|c_h\tilde c_h|<0.48$ at $95\%$ CL. As shown in ~\autoref{fig:chi2_125}, the neutron EDM constraint excludes a sizable fraction of the parameter space allowed by the differential rate alone. Upon including tomography, the projected $95\%$~CL region lies entirely within the region allowed by the neutron EDM constraint.

\begin{figure}[!tb]
    \centering
    \includegraphics[width=0.45\textwidth]{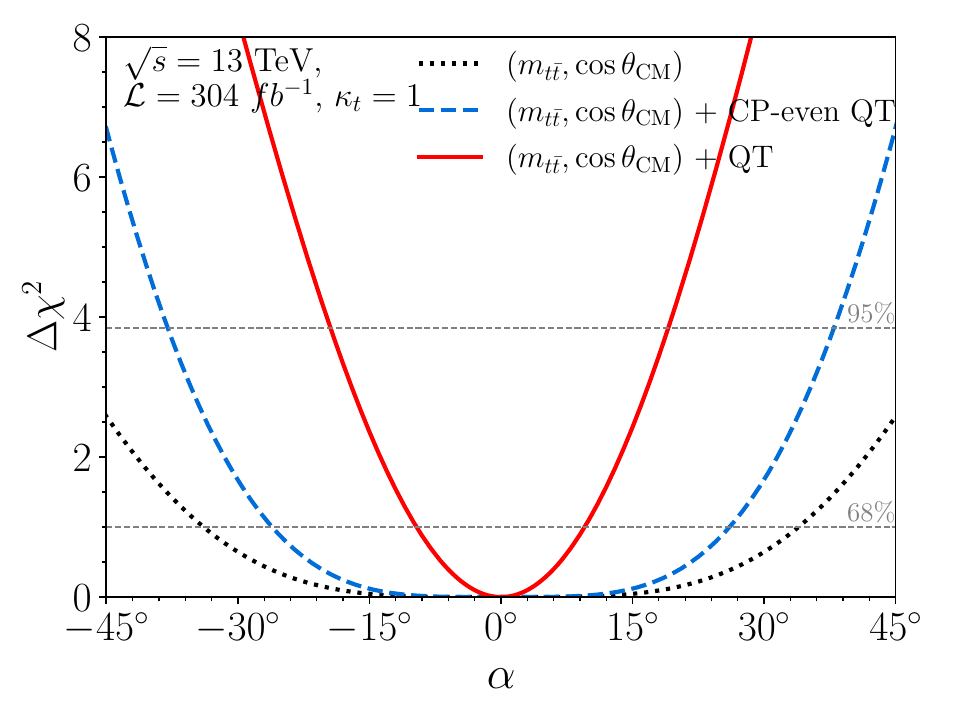}
    \includegraphics[width=0.45\textwidth]{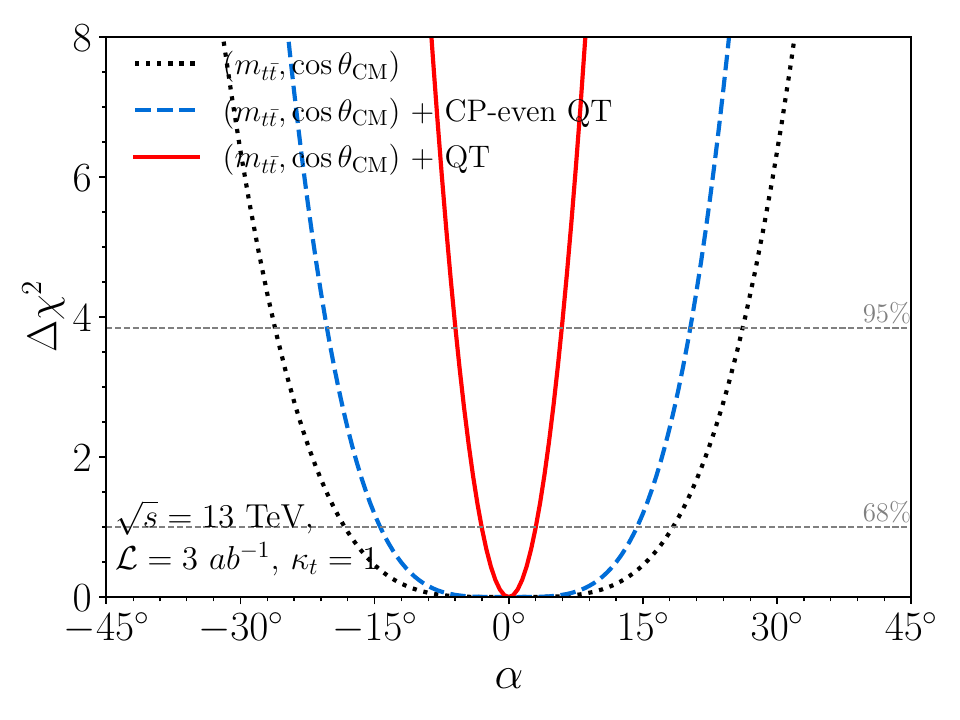}
    \caption{Expected sensitivity to the Higgs-top $CP$ phase $\alpha$ for $\kappa_t=1$ at $\sqrt{s}=13~\mathrm{TeV}$ and $\mathcal L=304~\mathrm{fb}^{-1}$ (left) and $3~\mathrm{ab}^{-1}$ (right). We consider three sets of observables: the differential $t\bar{t}$ rate in $(m_{t\bar{t}},|\cos\theta_{\mathrm{CM}}|)$ alone (black dotted), and its combination with the nine $CP$-even spin coefficients (blue dashed) or all fifteen coefficients (red solid). The horizontal lines indicate the nominal $68\%$ and $95\%$ CL thresholds for one parameter scan.}
    \label{fig:LL_alpha}
\end{figure}

\begin{figure}[!t]
    \centering
    \includegraphics[width=0.45\textwidth]{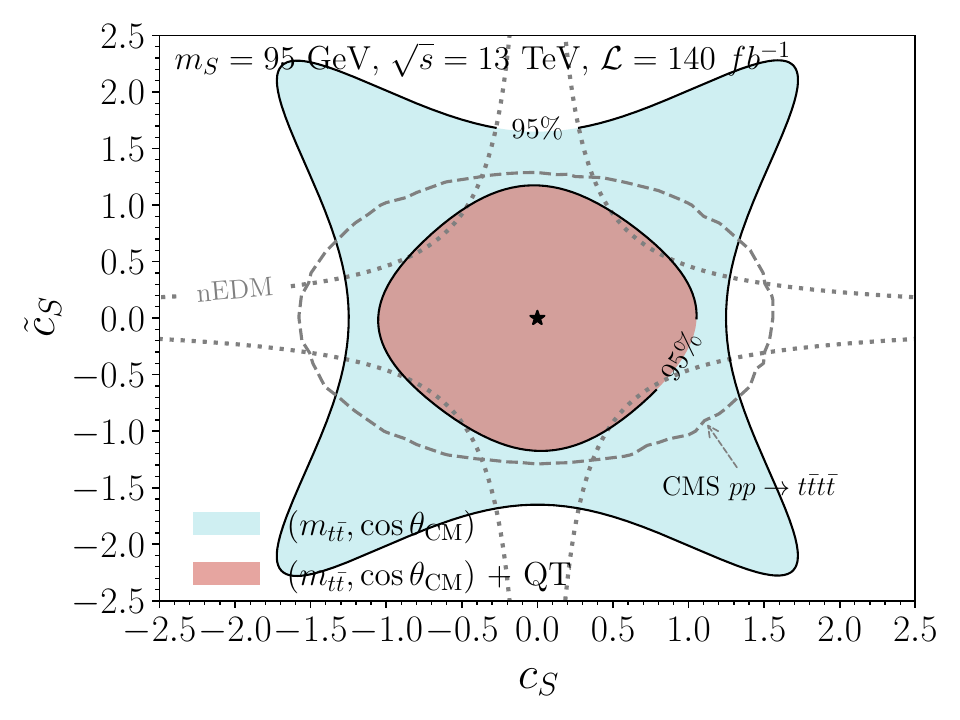} 
    \includegraphics[width=0.45\textwidth]{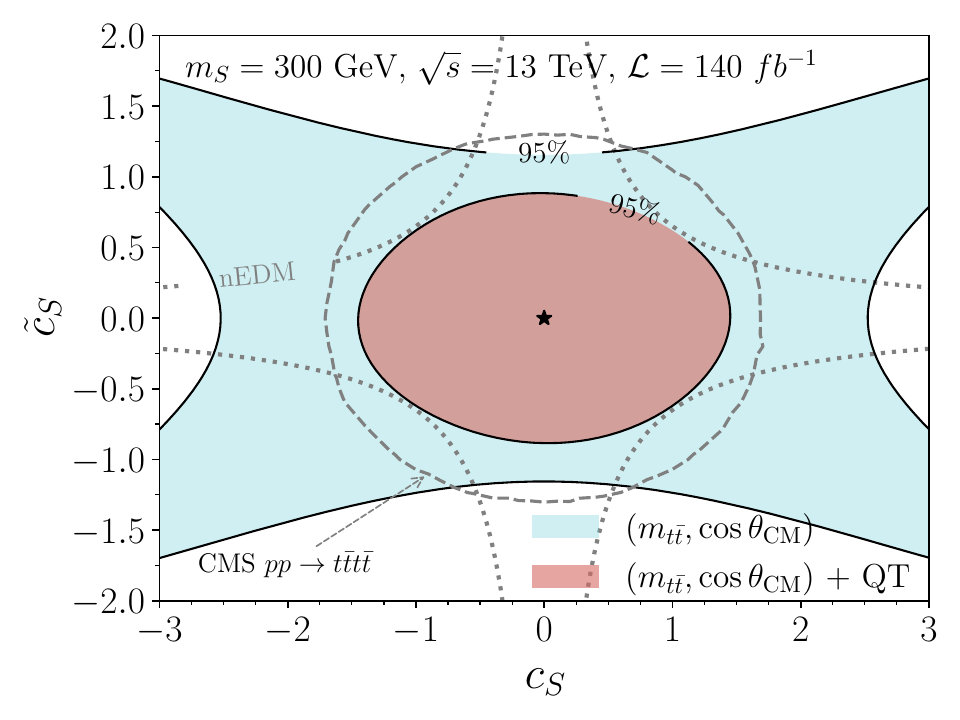}\\
    \includegraphics[width=0.45\textwidth]{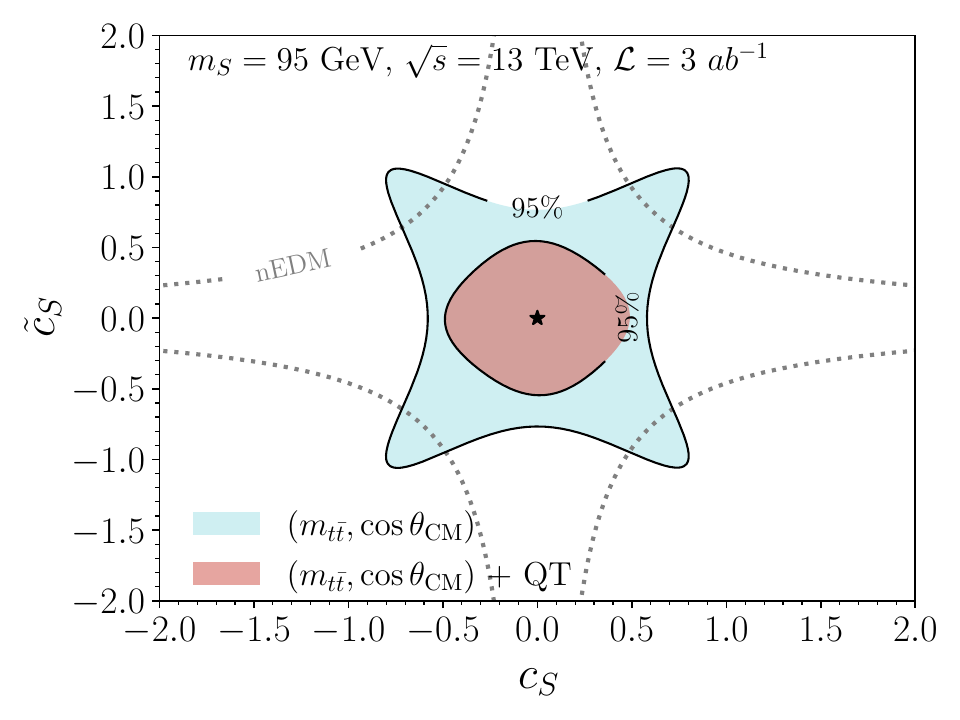}
    \includegraphics[width=0.45\textwidth]{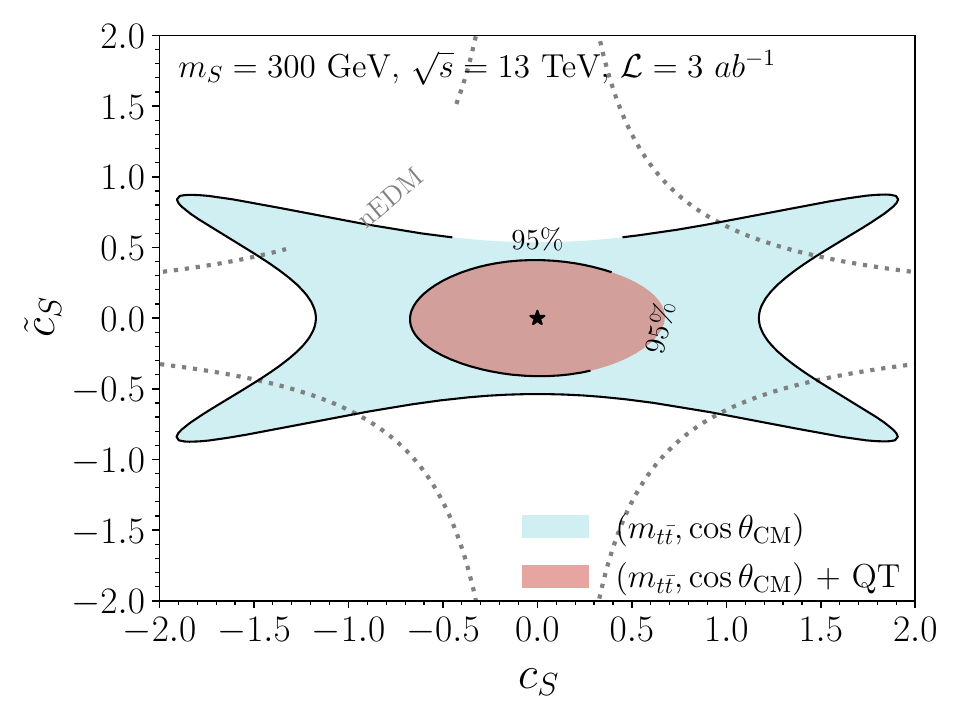}
    \caption{Expected $95\%$ CL allowed regions for the scalar-top couplings $(c_S,\tilde c_S)$ at $\sqrt{s}=13~\mathrm{TeV}$ for $m_S=95~\mathrm{GeV}$ (left) and $300~\mathrm{GeV}$ (right), assuming integrated luminosities of $140~\mathrm{fb}^{-1}$ (upper panels) and $3~\mathrm{ab}^{-1}$ (lower panels). We compare the sensitivity obtained from the differential rate in the $(m_{t\bar t},\cos\theta_{\mathrm{CM}})$ plane (light blue)  and in combination with quantum tomography (red). The dotted curves correspond to the neutron EDM bounds in~\autoref{tab:edm}. The dashed curves in the upper panels show our recast of the CMS four-top search~\cite{CMS:2019rvj}. The SM point, $(c_S,\tilde c_S)=(0,0)$, is indicated by a star ($\star$).}
    \label{fig:chi2_masses}
\end{figure}

In~\autoref{fig:LL_alpha}, we show the sensitivity to the Higgs-top $CP$ phase $\alpha$ for $\kappa_t=1$ at the LHC (left panel) and HL-LHC (right panel). In this case, $c_h^2-1=-\sin^2\alpha$ and $\tilde c_h^2=\sin^2\alpha$, so both terms in $\Delta\sigma_a^h$ suppress the rate near threshold. Even in the absence of the cancellation observed in~\autoref{fig:chi2_125}, we find a sizable improvement from tomography. With $304~\mathrm{fb}^{-1}$, the combined analysis with differential rate plus quantum tomography yields $|\alpha|\lesssim19^\circ$ at 95\%~CL. At $3~\mathrm{ab}^{-1}$, the expected $95\%$ CL limit improves from $|\alpha|\lesssim26^\circ$ for the differential rate alone to $20^\circ$ upon including the nine $CP$-even spin coefficients and to $6^\circ$ with full tomography. Most of this gain comes from the $CP$-odd observables. Of the six
$CP$-odd combinations, only $B_k^-$, $B_r^-$, $C_{nr}^-$ and $C_{nk}^-$ receive contributions from the scalar-pseudoscalar interference (see~\autoref{eq:PoddCPodd}). For $\kappa_t=1$, these contributions are proportional to $c_h\tilde c_h=\tfrac12\sin 2\alpha$ and thus linear in $\alpha$ near the SM point. The shifts in the rate and the $CP$-even spin coefficients are proportional to $\sin^2\alpha$ and first enter at order $\alpha^2$. Under our
luminosity extrapolation, the relative gain from the $CP$-odd observables thus increases as the allowed range narrows around $\alpha=0$.

\begin{figure}[!tb]
    \centering
    \includegraphics[width=0.65\textwidth]{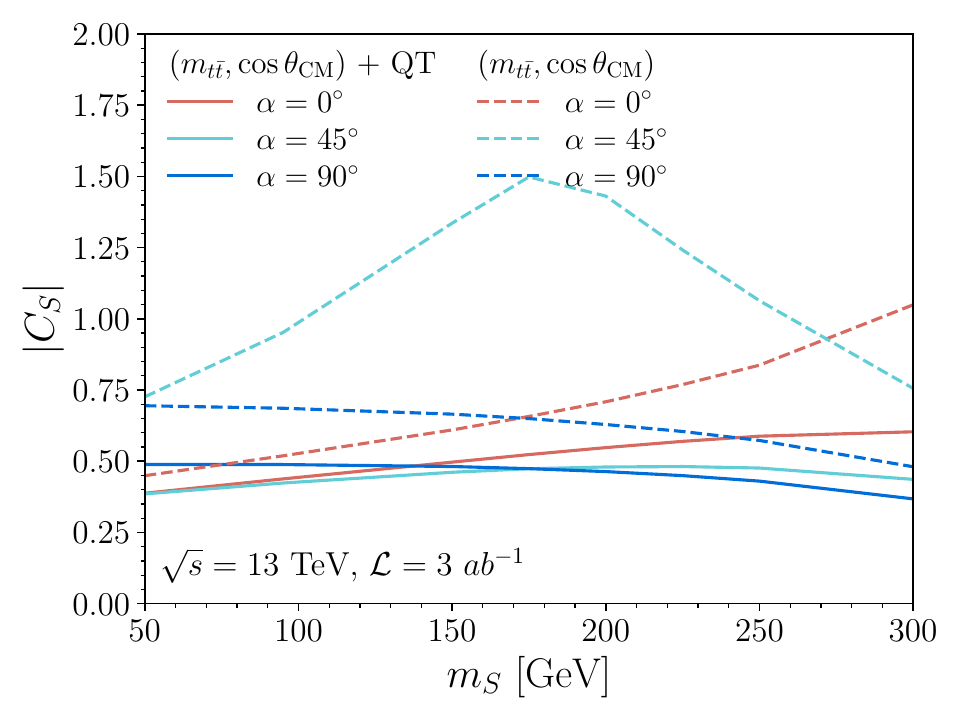}
    \caption{Expected $95\%$ CL upper limits on the scalar coupling modulus, $|C_S|=\sqrt{c_S^2+\tilde{c}_S^2}$, as a function of the scalar mass $m_S$ at$\sqrt{s}=13~\mathrm{TeV}$ and $\mathcal L=3~\mathrm{ab}^{-1}$. The results are presented for three representative $CP$ phases, $\alpha=0^\circ$, $45^\circ$, and $90^\circ$, considering the differential rate in the $(m_{t\bar{t}},\cos\theta_{\mathrm{CM}})$ plane alone (dashed lines) and in combination with quantum tomography (solid lines).}
    \label{fig:chi2_kt_mass}
\end{figure}

We now turn to the additional scalar $S$, keeping the Higgs-top coupling at its SM value. The two scenarios differ in their SM expansion points. For the Higgs, $c_h=1$ in the SM, allowing the scalar-pseudoscalar interference to contribute at first order in $\tilde{c}_h$. For $S$, both $c_S$ and $\tilde{c}_S$ vanish at the SM point, and all $S$-induced corrections to rate and spin coefficients start at second order in $c_S$ and $\tilde c_S$. In~\autoref{fig:chi2_masses}, we present the expected bounds on $(c_S,\tilde c_S)$ for $m_S=95~\mathrm{GeV}$ (left) and $300~\mathrm{GeV}$ (right). The upper panels show the constraints for $\mathcal{L} = 140$~fb$^{-1}$, while the lower ones show the results at HL-LHC. As in the Higgs case, the elongated branches of the rate contours reflect the partial cancellation between the contributions proportional to $c_S^2$ and $\tilde{c}_S^2$ near the $t\bar t$ threshold. Quantum tomography substantially improves the sensitivity along these branches, where the product $|c_S\tilde c_S|$ entering the $CP$-odd spin coefficients is enhanced. For $m_S=95~\mathrm{GeV}$ and $\mathcal{L}=3~\mathrm{ab}^{-1}$, quantum tomography reduces the maximum $|\tilde c_S|$ within the $95\%$ CL region from $1.1$ to $0.5$.

For comparison, we also consider the constraints from the measurement of the four-top production cross section. Although $S$ contributes to four-top production at tree-level, the higher production threshold strongly suppresses the rate. The CMS search~\cite{CMS:2019rvj} with $137~\mathrm{fb}^{-1}$ obtained an upper limit on the four-top total cross-section of 23~fb at  $95\%$ CL. Using the NLO SM prediction, $\sigma_{\rm SM}^{\rm NLO}(p p \to t \bar{t} t \bar{t}) = 12$~fb, and computing the contribution from $S$ to the total cross-section\footnote{We assume $\sigma_{\rm SM}^{\rm NLO}/\sigma_{\rm SM}^{\rm LO} \simeq \sigma_{\rm BSM}^{\rm NLO}/\sigma_{\rm BSM}^{\rm LO}$ and we rescale the LO BSM contribution by $K = 1.26$, obtained comparing our LO SM prediction to the SM NLO result.}, we obtain the dashed curves in the upper panels of~\autoref{fig:chi2_masses}.
We find that $t\bar t$ production with quantum tomography yields stronger constraints than four-top production for both $m_S$ values.

In~\autoref{fig:chi2_kt_mass}, we present the expected $95\%$ CL bounds on the coupling strength $|C_S|=\sqrt{c_S^2+\tilde c_S^2}$ as a function of $m_S$ for $\alpha=0^\circ$, $45^\circ$ and $90^\circ$ at the HL-LHC. As $m_S$ increases, the differential rate (dashed lines) becomes less sensitive to a pure scalar interaction and more sensitive to a pure pseudoscalar one~\cite{Maltoni:2024wyh}. The two bounds intersect at $m_S\simeq175~\mathrm{GeV}$, where we obtain $|C_S|\lesssim 0.65$. For $\alpha=45^\circ$, the scalar and pseudoscalar contributions largely cancel in the rate, weakening the
bound to $|C_S|\lesssim1.50$. At fixed $|C_S|$, this same admixture maximizes $|c_S\tilde c_S|$, which governs the $CP$-odd spin coefficients. Including tomography (solid lines) tightens the bound to $|C_S|\lesssim0.47$, an improvement by more than a factor of three.
Over the mass range $50~\mathrm{GeV}\leq m_S\leq300~\mathrm{GeV}$, the upper limit for equal couplings varies between $0.73$ and $1.50$ for the differential rate alone and between $0.39$ and $0.48$ with tomography.

\section{Summary}
\label{sec:summary}

The large $t\bar t$ production rate at the LHC has allowed CMS and ATLAS to constrain the strength of the top Yukawa coupling through its one-loop effects on the $t\bar t$ kinematic distributions~\cite{CMS:2020djy,ATLAS:2025ciy}. In the presence of both scalar and pseudoscalar Higgs-top couplings, however, their contributions to the rate can partially cancel near threshold, while their $CP$-violating interference vanishes upon summing over the top and antitop spins. In this work, we propose to address both limitations by combining the differential rate with quantum tomography of the $t\bar t$ spin state. We further extend this approach to additional top-philic scalars below the $t\bar t$ threshold.

To this end, we have computed the renormalized one-loop corrections to $t\bar t$ production induced by either the Higgs boson or an additional light scalar, retaining the spin correlations in the top quark decays. The angular distributions of the decay products give access to all three coupling structures. The $CP$-even spin coefficients probe different combinations of $c_\phi^2$ and $\tilde c_\phi^2$ than the differential rate, whereas the $CP$-odd observables isolate the interference proportional to $c_\phi\tilde c_\phi$. At the order considered, the polarization differences $B_k^-$ and $B_r^-$ probe the absorptive parts of the scalar-induced amplitudes, while the antisymmetric spin correlations $C_{nr}^-$ and $C_{nk}^-$ probe their dispersive parts. 

Binning in $m_{t\bar t}$ and $\cos\theta_{\mathrm{CM}}$ allows us to isolate regions of phase space where the magnitudes of the $CP$-odd polarization differences and antisymmetric spin correlations can substantially exceed their inclusive values. The $m_{t\bar t}$ spectrum also helps disentangle the scalar and pseudoscalar contributions to the differential rate, as their relative size and sign vary with the invariant mass.  We thus combine the differential rate with the full $t\bar{t}$ spin density matrix in each kinematic bin, exploiting the covariance matrix of the CMS lepton+jets measurement~\cite{CMS:2024zkc}. 

Despite the loop suppression, the expected sensitivity to $\tilde c_h$ from $t\bar t$ production with $304~\mathrm{fb}^{-1}$ at the LHC already surpasses the observed ATLAS constraint from $t\bar t h$ and $th$ production with $h\to\gamma\gamma$~\cite{ATLAS:2026dao}. For $\kappa_t=1$, the combined analysis yields an expected $95\%$~CL bound on the Higgs-top $CP$ phase of $|\alpha|\lesssim19^\circ$
at this luminosity, improving to $6^\circ$ at the HL-LHC with $3~\mathrm{ab}^{-1}$. Most of this gain comes from the $CP$-odd observables, which are linearly sensitive to $\alpha$ near the SM point, whereas the corrections to the rate and the $CP$-even spin coefficients first enter at order $\alpha^2$.

For an additional top-philic scalar $S$, we derive the expected bounds on the coupling strength $|C_S|$ for different $CP$ phases. The gain from quantum tomography is particularly pronounced where the scalar and pseudoscalar contributions to the differential rate largely cancel. This cancellation occurs for equal scalar and pseudoscalar couplings, precisely the admixture that maximizes $|c_S\tilde c_S|$ at fixed $|C_S|$. For $m_S=175~\mathrm{GeV}$ at the HL-LHC, tomography tightens the projected bound on $|C_S|$ from $1.50$ to $0.47$. More generally, for all three $CP$ hypotheses considered, we find that the HL-LHC can probe couplings of approximately
half the SM top Yukawa strength over the full mass range explored, $50~\mathrm{GeV}\leq m_S\leq300~\mathrm{GeV}$. Quantum tomography of the $t\bar t$ spin state thus provides a powerful analyzer of the underlying loop dynamics in continuum $t\bar t$ production, probing the $CP$ structure of Higgs and light-scalar interactions with top quarks independently of the scalar decay branching fractions.

\section*{Acknowledgments}
The work of DG is supported in part by US Department of Energy Grant Number DE-SC0016013. Some computing for this project was performed at the High Performance Computing Center at Oklahoma State University, supported in part through the National Science Foundation grant OAC-1531128 and OAC-2216084. AL is supported by FAPESP under grants no.~2018/25225-9 and 2021/01089-1 and CNPq grant no.~300278/2025-0.

\appendix
\section{Scalar-Induced One-Loop Corrections to $t\bar t$ Production}
\label{app:1-loop}

As discussed in \autoref{sec:CPV}, the Lagrangian introduced in \autoref{eq:Lag-S} can impact the $t \bar{t}$ production at the LHC through loop contributions.
The calculation of these contributions requires computing the renormalization counter-terms generated by the scalar-top interactions as well as the full one loop diagrams.
Furthermore, since we are interested in computing the amplitudes including the top decay, we allow for off-shell tops in our calculation and keep the self-energy corrections to all top propagators.

\begin{figure}
\centering
\begin{minipage}[c]{0.2\textwidth}
\includegraphics[scale=1.0]{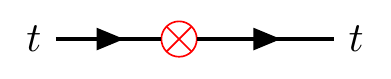}
\end{minipage}
\begin{minipage}[c]{0.2\textwidth}
\begin{equation*}
= i \Sigma_{\rm CT} 
\end{equation*}
\end{minipage}\\
\begin{minipage}[c]{0.2\textwidth}
\includegraphics[scale=1.0]{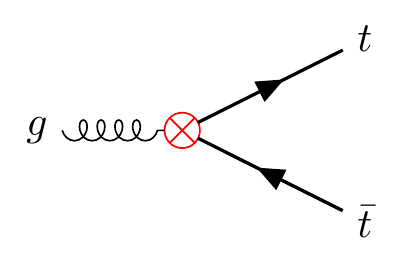}
\end{minipage}
\begin{minipage}[c]{0.2\textwidth}
\begin{equation*}
= i \Gamma_{\rm CT}^\mu
\end{equation*}
\end{minipage}
\caption{Counter-terms induced by the couplings in Eq.~\ref{eq:Lag-h}.}
\label{fig:selfCT}
\end{figure}

We adopt the on-shell renormalization scheme~\cite{Grimus:2016hmw,Denner:1991kt} which results in the following counter-terms for the 2- and 3-point diagrams shown in Figure~\ref{fig:selfCT}:
\begin{align}
i \Sigma_{\rm CT} & = i \left( \slashed{p} P_R C_R + \slashed{p} P_L C_L - C_S^{-} P_L - C_S^{+} P_R  \right) \\
i \Gamma_{\rm CT}^\mu & = i g_s T^A \gamma^\mu \left( C_L P_L + C_R P_R\right) 
\end{align}
where $P_{R(L)} = \frac{1}{2}\left(1 \pm \gamma^5 \right)$ and
\begin{align}
C_L & = \Re(\delta_{Z_L}) = C_R = \Re(\delta_{Z_R}) \equiv \delta_Z\\
C_S^{-} & = \frac{m_t}{2} \left( \delta_{Z_L} + \delta_{Z_R}^*\right) + \delta_m = m_t \delta_Z + \delta_m  + i m_t \tilde{\delta}_{Z}\\
C_S^{+} & = \frac{m_t}{2} \left( \delta_{Z_R} + \delta_{Z_L}^*\right) + \delta_m = m_t \delta_Z + \delta_m  - i m_t \tilde{\delta}_{Z}.
\end{align}
The terms $\delta_Z$ and $\tilde{\delta}_{Z}$ correspond to the real and imaginary parts of the wave function counter-terms for the left-handed and right-handed fields, $\delta_{Z_{L,R}} = \delta_Z \pm i \tilde{\delta}_{Z}$, while $\delta_m$ is the mass counter-term. These can be written in terms of the Passarino-Veltman functions $B_0(p^2) \equiv B_0(p^2,m_h^2,m_t^2)$, $B_1(p^2) \equiv B_1(p^2,m_h^2,m_t^2)$  and their derivatives\footnote{We include a factor $1/(2 \pi)^4$ in our definition of $B_i$. In addition, the relation $B_0(p^2,m_h^2,m_t^2) = -B_1(p^2,m_h^2,m_t^2) - B_1(p^2,m_t^2,m_h^2)$ can be used in Eqs.\ref{eq:deltaZ}-\ref{eq:deltaZT} to derive the results  obtained in Refs.~\cite{Maltoni:2024wyh,Erdogan:2026cbe}. We point out, however, that the expression for the counter-term obtained in Eq.A.6 from Ref.~\cite{Maltoni:2024wyh} seems to have a typo in the ordering of the masses in the argument of the $B_1$ loop functions.}:
\begin{align}
\delta_Z & = -\pi^2 \frac{m_t^2}{v^2}\left\{ \left(c_\phi^2 + \tilde c_\phi^2\right) \left[  B_0(m_t^2) + B_1(m_t^2) + 2 m_t^2 \frac{\partial B_1}{\partial p^2}(m_t^2)\right] + 4 m_t^2  c_\phi^2 \frac{\partial B_0}{\partial p^2}(m_t^2)  \right\} \label{eq:deltaZ}\\
\delta_m & = \pi^2 \frac{m_t^2}{v^2}  m_t \left[ \left(c_\phi^2 + \tilde c_\phi^2\right) B_1(m_t^2) + 2 c_\phi^2 B_0(m_t^2) \right] \label{eq:deltaM}\\
\tilde{\delta}_Z & = -2 \pi^2 \frac{m_t^2}{v^2} c_\phi \tilde c_\phi B_0(m_t^2) \label{eq:deltaZT}
\end{align}
Note that the $CP$-violating contribution proportional to $c_\phi \tilde c_\phi$ appears in the top self-energy and, among the counterterms, in $\widetilde{\delta}_Z$, which cancels the corresponding UV divergence. For the spin-summed $t\bar t$ cross section considered in Ref.~\cite{Maltoni:2024wyh}, this $CP$-odd contribution vanishes. This is no longer the case once the top spin information is retained. In this case, the $CP$-odd contribution enters the spin density matrix, and $\widetilde{\delta}_Z$ is required for its consistent renormalization. In our calculation, the spin information is retained through the spin correlated top decays, whose angular distributions provide the analyzers used to reconstruct the production density matrix.

\begin{figure}[htpb]
    \centering
    \[
    \begin{aligned}
    \mathcal{F}^\mu\left(p_g,p_t,p_{\bar{t}}\right)
    &=
    \vcenter{\hbox{\includegraphics[scale=1.0]{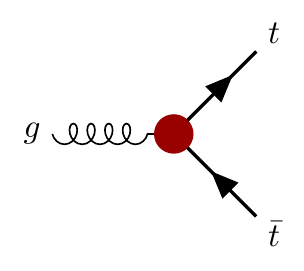}}}
    =
    \vcenter{\hbox{\includegraphics[scale=1.0]{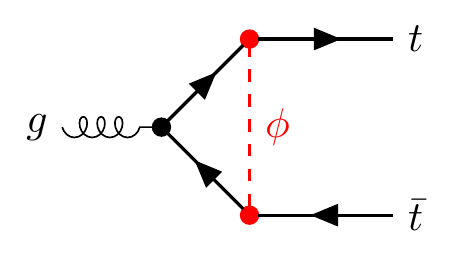}}}
    +
    \vcenter{\hbox{\includegraphics[scale=1.0]{diagrams/gTTCT}}}
    \\
    &\quad +
    \vcenter{\hbox{\includegraphics[scale=1.0]{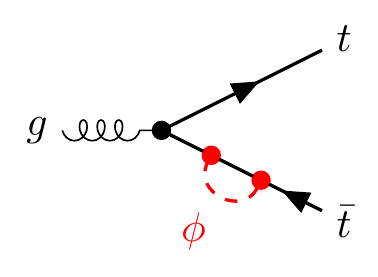}}}
    +
    \vcenter{\hbox{\includegraphics[scale=1.0]{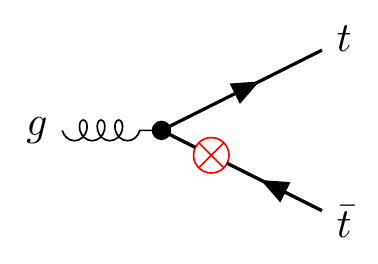}}}
    \\
    &\quad +
    \vcenter{\hbox{\includegraphics[scale=1.0]{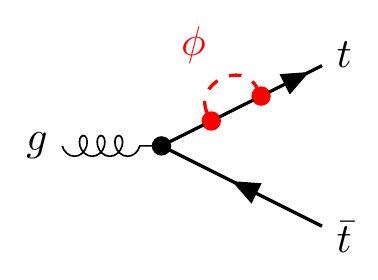}}}
    +
    \vcenter{\hbox{\includegraphics[scale=1.0]{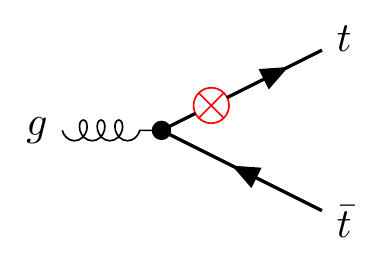}}}
    \end{aligned}
    \]
    \caption{Definition of the renormalized 3-point form factor
    $\mathcal{F}^\mu\left(p_g,p_t,p_{\bar{t}}\right)$.}
    \label{fig:formFactorsTri}
\end{figure}

\begin{figure}[htpb]
    \centering
    \[
    \begin{aligned}
    \mathcal{F}^{\mu\nu}\left(p_{g_a},p_{g_b},p_t,p_{\bar{t}}\right)
    =
    \vcenter{\hbox{\includegraphics[scale=1.0]{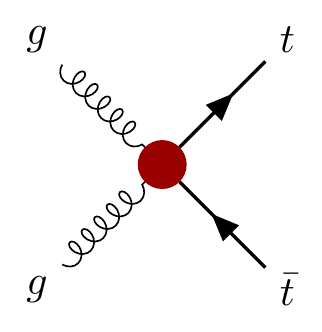}}}
    & =
    \vcenter{\hbox{\includegraphics[scale=1.0]{diagrams/ggToTTBoxVLF}}}
    +
    \vcenter{\hbox{\includegraphics[scale=1.0]{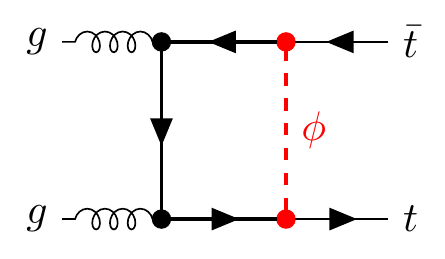}}}
    \\
    &\quad
    \textcolor{red}{-}\,\vcenter{\hbox{\includegraphics[scale=1.0]{diagrams/ggToTTSelfVLF}}}
    \textcolor{red}{-}\,\vcenter{\hbox{\includegraphics[scale=1.0]{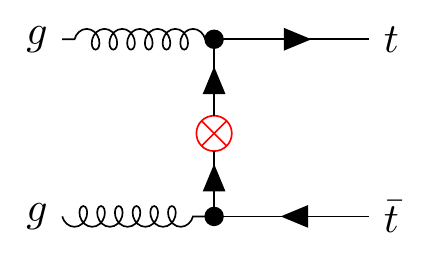}}}
    \\
    &\quad
    \textcolor{red}{-}\,\vcenter{\hbox{\includegraphics[scale=1.0]{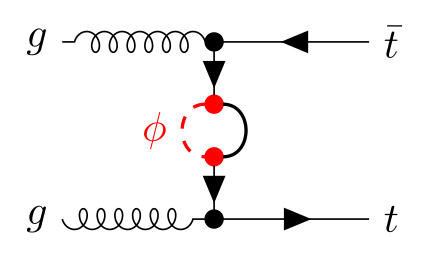}}}
    \textcolor{red}{-}\,\vcenter{\hbox{\includegraphics[scale=1.0]{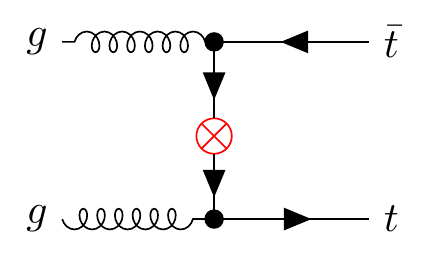}}}
    \end{aligned}
    \]
    \caption{Definition of the renormalized 4-point form factor
    $\mathcal{F}^{\mu\nu}\left(p_{g_a},p_{g_b},p_t,p_{\bar{t}}\right)$.}
    \label{fig:formFactorsBox}
\end{figure}

\begin{figure}[htpb]
    \centering
    \[
    \mathcal{F}_h^{\mu\nu}\left(p_{g_a},p_{g_b},p_h\right) = \vcenter{\hbox{\includegraphics[scale=1.0]{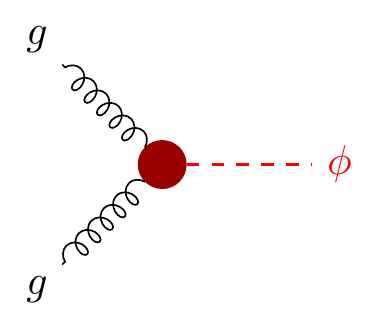}}} =
    \vcenter{\hbox{\includegraphics[scale=1.0]{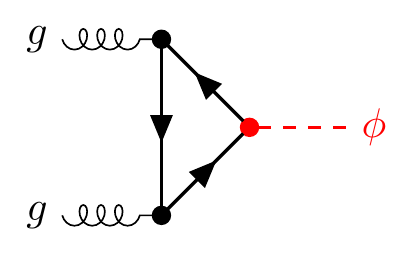}}}  +  \vcenter{\hbox{\includegraphics[scale=1.0]{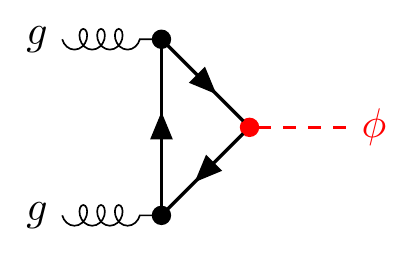}}}
    \]
    \caption{Definition of the 3-point form factor $\mathcal{F}_h^{\mu\nu}\left(p_{g_a},p_{g_b},p_h\right)$.}
    \label{fig:formFactorsS}
\end{figure}

\begin{figure}[htpb]
    \centering
    \[
    \begin{aligned}
    \vcenter{\hbox{\includegraphics[scale=1.0]{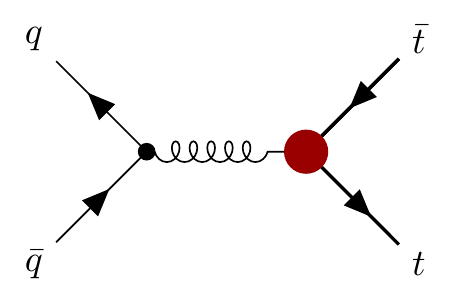}}} 
    \vcenter{\hbox{\includegraphics[scale=1.0]{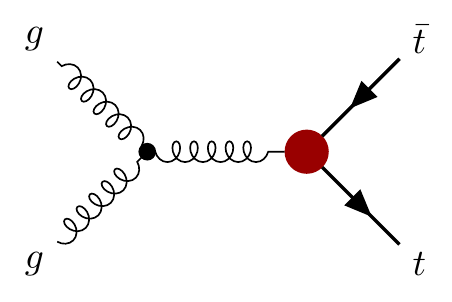}}}  
    \vcenter{\hbox{\includegraphics[scale=1.0]{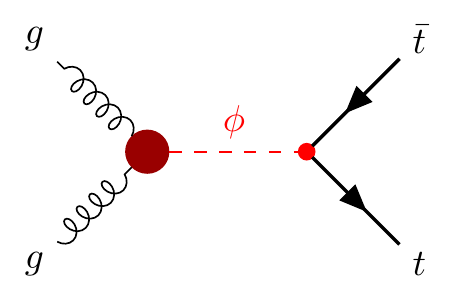}}} 
    \vcenter{\hbox{\includegraphics[scale=1.0]{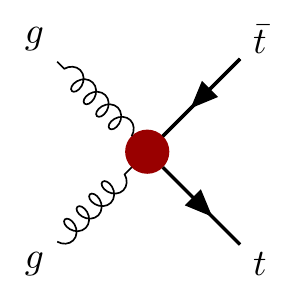}}} \\
    \vcenter{\hbox{\includegraphics[scale=1.0]{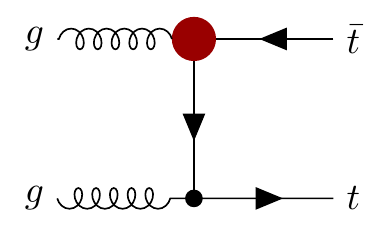}}} \; \vcenter{\hbox{\includegraphics[scale=1.0]{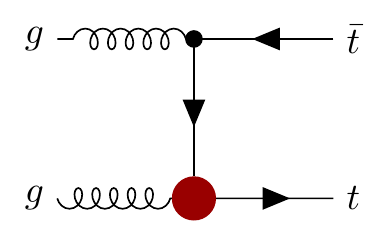}}} \; \vcenter{\hbox{\includegraphics[scale=1.0]{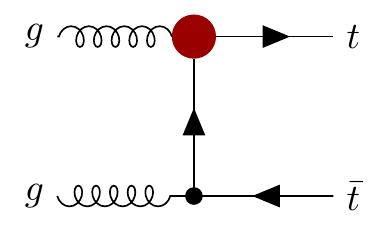}}} \; \vcenter{\hbox{\includegraphics[scale=1.0]{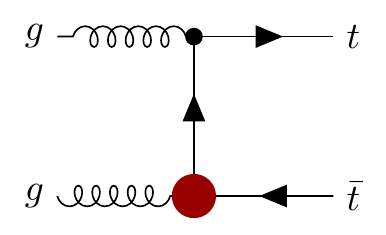}}}
    \end{aligned}
    \]
\caption{Leading 1-loop diagrams for $p p \to t  \bar{t}$. The vertices in dark red represent the form factors defined in Figs.~\ref{fig:formFactorsTri}, \ref{fig:formFactorsBox}
 and \ref{fig:formFactorsS}. The final states of the top and anti-top decays are omitted for simplicity.} \label{fig:loopDiags}
\end{figure}

The renormalized (UV finite) contributions to $pp\to t\bar t\to
b\ell\nu_\ell + b q q'$ can then be computed through the definition of form-factors encoding the full 1-loop diagrams as well as the respective counter-terms.
The form factors for the $gt\bar{t}$, $ggt\bar{t}$ and $gg\phi$ vertices are shown diagrammatically in \autoref{fig:formFactorsTri}, \ref{fig:formFactorsBox}
 and \ref{fig:formFactorsS}, respectively.
 The external momenta ($p_a$) are not assumed to be the on-shell, allowing for off-shell tops. Using these form factors, the leading 1-loop BSM contributions to $t \bar{t}$ production and decay are
given by the diagrams in \autoref{fig:loopDiags}, where we have omitted the decay final states for simplicity.
Note that the t-channel diagrams in the second row include both the self-energy corrections to the outgoing top legs as well as the loop for the internal propagator. Although the corrections to the external legs are properly accounted for by the form factors, the loop corrections to the internal propagator are duplicated. This double counting is corrected by the $\mathcal{F}^{\mu\nu}$ form factor from \autoref{fig:formFactorsBox} which includes the required subtraction of the duplicated t-channel loop diagrams.

The analytical expressions for the form factors (written in terms of Passarino-Veltman functions) were computed using FeynArts~\cite{Hahn:2000kx}, FeynCalc~\cite{Shtabovenko:2023idz} and FeynHelpers~\cite{Shtabovenko:2016whf}.
The form factors were then included in a UFO model as couplings with non-trivial Lorentz structures, which allows for Monte Carlo event generation using {\tt MadGraph5\_aMC@NLO}~3.7~\cite{Alwall:2014hca}.
An interface to the {\tt Collier}~\cite{Denner:2014gla} library was used to numerically compute the loop functions at each external momentum configuration. 

\section{Electric Dipole Moments}
\label{app:edm}

Electric dipole moment (EDM) measurements provide complementary constraints on the $CP$ structure of the interactions in Eq.~\eqref{eq:Lag-S}. Following Ref.~\cite{Brod:2013cka}, we isolate the top quark contribution to the Weinberg operator~\cite{Weinberg:1989dx}, whose two-loop matching coefficient is determined only by the interactions in Eq.~\eqref{eq:Lag-S}. We update their analysis using the neutron EDM limit $|d_n|<1.8\times10^{-26}\,e\,\text{cm}$ at 90\% CL~\cite{Abel:2020pzs} and extend it to an additional top-philic scalar $S$ as a function of its mass. The resulting constraint, Eq.~\eqref{eq:edm_bound}, probes the product $c_\phi\tilde c_\phi$ through the two-loop matching onto the Weinberg operator~\cite{Weinberg:1989dx,Brod:2013cka}. We restrict our analysis to the neutron EDM. The $^{199}$Hg EDM can provide comparable sensitivity to the Weinberg operator,
but its interpretation involves additional nuclear structure uncertainties~\cite{Osamura:2022rak}.

For SM-like Higgs couplings to light fermions, Barr-Zee contributions to EDMs yield substantially stronger constraints, notably $|\tilde c_h|\lesssim4.4\times10^{-4}$ at 90\% CL from the electron EDM~\cite{Brod:2013cka,Brod:2023wsh,Roussy:2022cmp}. While this yields stringent limits, their interpretation relies on assumptions about the strength and $CP$ structure of the Higgs-electron coupling, both of which remain largely unconstrained by collider measurements. A smaller electron Yukawa coupling suppresses the EDM contributions, while a nonzero pseudoscalar component can lead to cancellations among the Barr-Zee amplitudes. In particular, searches for $h\to e^+e^-$ still allow $|\kappa_e|\lesssim240$ for a purely scalar coupling~\cite{CMS:2022urr}. Even for the Higgs-bottom interaction, whose magnitude is constrained by LHC measurements~\cite{ATLAS:2022vkf,CMS:2022dwd}, its $CP$ structure remains unresolved. The top-induced Barr-Zee contributions to the bottom quark CEDM, proportional to $\kappa_b\tilde c_h$ and $\tilde\kappa_b c_h$, induce additional contributions to the Weinberg operator at the bottom quark threshold, which can interfere constructively or destructively with the two-loop top quark contribution~\cite{Brod:2013cka}. For our purposes, it is particularly useful to isolate the contribution that depends exclusively on the couplings in Eq.~\eqref{eq:Lag-S}. Therefore, we  follow Ref.~\cite{Brod:2013cka}, retaining the two-loop matching contribution to the Weinberg operator and its subsequent QCD evolution. This provides a common reference constraint for $h$ and $S$. 

Below the weak scale we use the effective Lagrangian
\begin{equation}
\mathcal L_{\rm CP}=-\frac{w}{3}\,f^{abc}G^a_{\mu\sigma}G^{b,\sigma}{}_{\nu}\widetilde G^{c,\mu\nu}
-\frac{i}{2}\sum_{q}\bar q\,\sigma^{\mu\nu}\gamma_5\left(d_q F_{\mu\nu}+g_s\tilde d_q\,T^aG^a_{\mu\nu}\right)q\,,
\label{eq:edm_Leff}
\end{equation}
with $\widetilde G^{\mu\nu}=\epsilon^{\mu\nu\rho\sigma}G_{\rho\sigma}/2$, $\epsilon^{0123}=+1$ and ${\rm tr}(T^aT^b)=\delta^{ab}/2$. At $\mu_W=m_t$, the two-loop matching gives~\cite{Brod:2013cka}
\begin{align}
w(\mu_W)&=\frac{g_s}{4}\,\frac{\alpha_s}{(4\pi)^3}\,\sqrt2G_F\,c_\phi\tilde c_\phi\,f_3(x_\phi)\,,
\qquad x_\phi=\frac{m_t^2}{m_\phi^2}\,,
\label{eq:edm_w}\\
f_3(x)&=4x^2\int_0^1\!du\int_0^1\!dv\,\frac{u^3v^3(1-v)}{\left[xv(1-uv)+(1-u)(1-v)\right]^2}\,.
\label{eq:edm_f3}
\end{align}
Evaluating Eq.~\eqref{eq:edm_f3} numerically,\footnote{We use the top quark pole mass $m_t=172.5$~GeV, as in \autoref{eq:input}. Employing instead the $\overline{\rm MS}$ mass, as in Ref.~\cite{Brod:2013cka}, changes $f_3(x_\phi)$ by  at most about $3\%$ over the scalar mass range considered here, well below the hadronic uncertainties discussed below. This mass-scheme dependence is of higher order in QCD.} we find $f_3(x_h)=0.886$ for $m_h=125$~GeV. 

With $C_1^q=d_q/(eQ_qm_q)$, $C_2^q=\tilde d_q/m_q$ and $C_3=w/g_s$, the leading-logarithmic (LL) evolution is given by
\begin{equation}
\mu\frac{d\vec C}{d\mu}=\frac{\alpha_s}{4\pi}\,\gamma_0^T\vec C\,,\qquad
\gamma_0=\begin{pmatrix}32/3&0&0\\32/3&28/3&0\\0&-6&14+4n_f/3\end{pmatrix},
\label{eq:edm_ADM}
\end{equation}
so that $\vec C(\mu_l)=[\alpha_s(\mu_h)/\alpha_s(\mu_l)]^{\gamma_0^T/(2\beta_0)}\,\vec C(\mu_h)$ with $\beta_0=11-2n_f/3$. For the LL evolution we
use $\alpha_s(\mu_W)=0.109$, $\alpha_s(m_b)=0.213$ and $\alpha_s(1\,\text{GeV})=0.36$, with five active flavors down to $m_b=4.18$~GeV and four below~\cite{Brod:2013cka}. The Weinberg source at $\mu_W$ then evolves into
\begin{equation}
\left(C_1^q,\,C_2^q,\,C_3\right)_{1\,\text{GeV}}=\left(-0.0665,\,0.1515,\,0.2205\right)C_3(\mu_W)\,,\qquad
\frac{w(1\,\text{GeV})}{w(\mu_W)}=0.40\,.
\label{eq:edm_column}
\end{equation}

\begin{table}[t]
\centering
\setlength{\tabcolsep}{4.5pt}
\begin{tabular}{rccccccccc}
\toprule
$m_\phi$ [GeV]&50&95&125&150&175&200&225&250&300\\
\midrule
$f_3(x_\phi)$&0.975&0.926&0.886&0.851&0.816&0.782&0.748&0.715&0.655\\
$|c_\phi\tilde c_\phi|_{\rm max}$&0.43&0.46&0.48&0.50&0.52&0.54&0.57&0.59&0.65\\
\bottomrule
\end{tabular}
\caption{Upper bounds on $|c_\phi\tilde c_\phi|$ from Eq.~\eqref{eq:edm_bound}, using the  Gaussian $95\%$ CL limit
$|d_n|<2.2\times10^{-26}\,e\,\mathrm{cm}$ inferred from Ref.~\cite{Abel:2020pzs} and the central hadronic inputs, $(\xi_q,M_G)=(1,+22~\mathrm{MeV})$.}
\label{tab:edm}
\end{table}

At $\mu_H=1$~GeV, we use~\cite{Pospelov:2000bw,Demir:2002gg,Brod:2013cka}
\begin{equation}
\frac{d_n}{e}=\xi_q\left[1.4\,\frac{d_d-0.25\,d_u}{e}+1.1\left(\tilde d_d+0.5\,\tilde d_u\right)\right]+M_G\,w\,,
\label{eq:edm_hadronic}
\end{equation}
with $\xi_q=1\pm0.5$, $M_G=(22\pm10)$~MeV, $m_u=2.4$~MeV and $m_d=5.4$~MeV at 1~GeV~\cite{Brod:2013cka}. Combining Eqs.~\eqref{eq:edm_w}--\eqref{eq:edm_hadronic}, we obtain
\begin{equation}
\frac{d_n}{e}=10^{-25}\,\mathrm{cm}\,
\frac{f_3(x_\phi)}{f_3(x_h)}
\left(0.0516\,\xi_q
+0.0186\,\frac{M_G}{\mathrm{MeV}}\right)
c_\phi\tilde c_\phi.
\label{eq:edm_dn}
\end{equation}
The first term in parentheses collects the light quark EDMs and CEDMs generated by operator mixing. It amounts to 11\% of the total for central inputs, so that the constraint is controlled by the term proportional to $M_G$. Combining the statistical and systematic uncertainties of $d_n=(0.0\pm1.1_{\rm stat}\pm0.2_{\rm sys})
\times10^{-26}\,e\,\mathrm{cm}$ in quadrature~\cite{Abel:2020pzs}, the Gaussian $95\%$ interval gives $|d_n|<1.96\sqrt{1.1^2+0.2^2}\times10^{-26}\,e\,\mathrm{cm}\simeq2.2\times10^{-26}\,e\,\mathrm{cm}$.
Using this result, we find
\begin{equation}
|c_\phi\tilde c_\phi|
<\frac{0.22}
{0.0516\,\xi_q+0.0186\,M_G/\mathrm{MeV}}
\frac{f_3(x_h)}{f_3(x_\phi)}.
\label{eq:edm_bound}
\end{equation}
For the Higgs boson this gives $|\tilde c_h|<0.48$ at $c_h=\pm1$  at $95\%$ CL, for the central hadronic inputs. Table~\ref{tab:edm} shows the upper bounds on $|c_\phi\tilde c_\phi|$ as a function of the scalar mass $m_\phi$. The hadronic inputs dominate the theoretical uncertainty~\cite{Haisch:2019bml}. Varying $\xi_q\in[0.5,1.5]$ and $M_G\in[12,32]$~MeV independently changes these bounds by factors of approximately $0.7$--$1.9$ relative to their central values. 

\bibliographystyle{JHEP}
\bibliography{references}
\end{document}